%% file: main.tex
\documentclass[sigconf,nonacm]{acmart}

\usepackage{xspace}
\newcommand{\system}{\textsc{UniBays}\xspace}

\usepackage{xcolor}
\usepackage{tikz}
\usepackage{enumitem}
\usepackage{amsmath}
\usepackage{multirow}
\usepackage{listings}

\usepackage{colortbl}
\usepackage{pifont}
\definecolor{tbOursText}{HTML}{6B4A2B}
\definecolor{tbMuted}{HTML}{8A8580}
\definecolor{tbGain}{HTML}{3A7D44}
\definecolor{tbNo}{HTML}{C0392B}
\definecolor{tbM1}{HTML}{F7F0E6}
\definecolor{tbM2}{HTML}{EEDFCB}
\definecolor{tbM3}{HTML}{E1C8A8}
\definecolor{tbM4}{HTML}{CFAB83}
\definecolor{tbOpF}{HTML}{5F7F96}
\definecolor{tbOpJ}{HTML}{B4663F}
\definecolor{tbOpC}{HTML}{7A8B4F}
\definecolor{tbOpR}{HTML}{8D6683}
\definecolor{tbOpL}{HTML}{8A8178}
\newcommand{\best}[1]{\textbf{#1}}

\newcommand{\scenlabel}[1]{{\footnotesize\bfseries #1}}
\newcommand{\gain}[1]{\textcolor{tbGain}{\textbf{#1$\times$}}}
\DeclareRobustCommand{\unsup}{\textcolor{tbNo}{\ding{55}}}
\DeclareRobustCommand{\stg}[1]{\opchip{tbMuted}{S#1}}
\newcommand{\tbCostTpl}{\textbf{0.0000}}
\newcommand{\tbLatTpl}{\textbf{0000.00}}
\makeatletter
\newlength{\tb@w}
\newcommand{\tb@tile}[3]{\settowidth{\tb@w}{#2}\addtolength{\tb@w}{2.4pt}%
  \tikz[baseline=(t.base)]\node[fill=#1,rounded corners=1pt,inner xsep=1.2pt,
    inner ysep=0.8pt,outer sep=0pt,minimum width=\tb@w,
    text height=1.6ex,text depth=0.3ex] (t) {#3};}
\newcommand{\tb@level}[5]{\def\tb@col{}%
  \ifdim#1pt<#2pt\relax\else
  \ifdim#1pt<#3pt\relax\def\tb@col{tbM1}\else
  \ifdim#1pt<#4pt\relax\def\tb@col{tbM2}\else
  \ifdim#1pt<#5pt\relax\def\tb@col{tbM3}\else
  \def\tb@col{tbM4}\fi\fi\fi\fi}
\newcommand{\tb@shade}[7]{\tb@level{#2}{#4}{#5}{#6}{#7}%
  \ifx\tb@col\@empty #1{#2}%
  \else\expandafter\tb@tile\expandafter{\tb@col}{#3}{#1{#2}}\fi}
\newcommand{\tb@cst}[2]{\tb@shade{#1}{#2}{\tbCostTpl}{0.001}{0.01}{0.1}{1}}
\newcommand{\tb@lat}[2]{\tb@shade{#1}{#2}{\tbLatTpl}{1}{10}{100}{1000}}
\newcommand{\cst}{\@ifstar{\tb@cst\best}{\tb@cst\@firstofone}}
\newcommand{\tblatency}{\@ifstar{\tb@lat\best}{\tb@lat\@firstofone}}
\definecolor{tbTO}{HTML}{DCDAD9}
\newcommand{\spent}[1]{$\geq$#1}
\newcommand{\tb@dots}{\foreach \i in {0,...,15}{\foreach \j in {0,...,7}{%
  \fill[white] ([shift={(\i*2pt+1pt,\j*2pt+1pt)}]path picture bounding box.south west)
    circle (0.4pt);}}}
\newcommand{\tb@toval}{2{,}000\raisebox{-0.2em}{$^T$}\kern-\scriptspace}
\newcommand{\timedout}{\settowidth{\tb@w}{\tb@toval}\addtolength{\tb@w}{4.4pt}%
  \tikz[baseline=(v.base)]\node[fill=tbTO,path picture={\tb@dots},
    rounded corners=2pt,inner xsep=2.2pt,inner ysep=0.75pt,outer sep=0pt,
    minimum width=\tb@w,text height=1.0em,text depth=0.34em]
    (v) {\tb@toval};}
\newsavebox{\tb@stbox}
\newcommand{\tbStageTpl}{\stg{1}\hspace{0.4em}100.00\%}
\newcommand{\stages}[1]{%
  \sbox{\tb@stbox}{\renewcommand{\arraystretch}{0.85}%
    \begin{tabular}{@{}l@{\hspace{0.4em}}c@{}}#1\end{tabular}}%
  \settowidth{\tb@w}{\tbStageTpl}\addtolength{\tb@w}{4pt}%
  \tikz[baseline={([yshift=-0.8ex]s.center)}]{%
    \node[draw=tbMuted!55,line width=0.4pt,rounded corners=1.5pt,
      inner xsep=2pt,inner ysep=0.5pt,outer sep=0pt,minimum width=\tb@w]
      (s) {\usebox{\tb@stbox}};
    \path ([yshift=0.9pt]s.north) ([yshift=-0.9pt]s.south);}}
\newcommand{\tb@spanrule}{{\color{tbMuted!60}\leaders\hrule height 0.65ex depth -0.55ex\hfill}}
\newcommand{\tb@spancap}{{\color{tbMuted!60}\vrule height 0.95ex depth -0.25ex width 0.4pt}}
\newcommand{\shared}[1]{\tb@spancap\tb@spanrule\hspace{0.4em}#1\hspace{0.4em}\tb@spanrule\tb@spancap}
\makeatother
\DeclareRobustCommand{\magswatch}[1]{{\setlength{\fboxsep}{0pt}%
  \setlength{\fboxrule}{0.3pt}\fcolorbox{tbMuted}{#1}{\rule{0pt}{1.3ex}\rule{1.6ex}{0pt}}}}
\DeclareRobustCommand{\magramp}{\magswatch{white}\,\magswatch{tbM1}\,%
  \magswatch{tbM2}\,\magswatch{tbM3}\,\magswatch{tbM4}}
\DeclareRobustCommand{\opchip}[2]{%
  \tikz[baseline=(op.base)]\node[fill=#1!18,text=#1!85!black,
    rounded corners=1pt,inner xsep=1pt,inner ysep=0.6pt,outer sep=0pt,
    minimum width=1.6ex,text depth=0pt,font=\tiny\sffamily\bfseries]
    (op) {#2};}
\DeclareRobustCommand{\opF}{\opchip{tbOpF}{F}}
\DeclareRobustCommand{\opJ}{\opchip{tbOpJ}{J}}
\DeclareRobustCommand{\opC}{\opchip{tbOpC}{C}}
\DeclareRobustCommand{\opR}{\opchip{tbOpR}{R}}
\DeclareRobustCommand{\opL}{\opchip{tbOpL}{L}}
\definecolor{jevcodegreen}{rgb}{0.228,0.695,0.195}
\definecolor{jevcodepink}{rgb}{0.7539,0.1992,0.4531}
\definecolor{jevcodeblue}{rgb}{0.1914,0.457,0.707}
\definecolor{jevcodegray}{rgb}{0.59,0.59,0.59}
\definecolor{jevcodeyellow}{rgb}{0.9254,0.5529,0.366666667}
\lstdefinelanguage{JevSQL}{
    morekeywords={CREATE,MODEL,ON,PROMPT,PATH,API,SELECT,FROM,WHERE,HAVING,
                  ORDER,GROUP,BY,DESC,ASC,AS,LLM,AGG,OPTIONS,INNER,NATURAL,
                  TABLE,JOIN,AND,OR,WITH,LIMIT,TEMP,VIEW,AVG,COUNT,ROUND,
                  INTEGER,VARCHAR,BOOLEAN,DOUBLE,
                  SET,SECRET,TYPE,PROVIDER,VARIABLE,MAP},
    sensitive=true,
    morecomment=[l]{--},
    morecomment=[s]{/*}{*/},
    moredelim=[s][\color{jevcodepink}]{\{\{}{\}\}},
    morestring=**[d]{'},
    morestring=[d]{\\'},
    morestring=**[d]{"}
}
\lstdefinestyle{jevsql}{
    language=JevSQL,
    basicstyle=\footnotesize\ttfamily,
    keywordstyle=\color{jevcodegreen}\bfseries,
    stringstyle=\color{jevcodeblue},
    commentstyle=\color{jevcodeyellow}\bfseries,
    backgroundcolor=\color{white},
    columns=fullflexible,
    keepspaces=true,
    showspaces=false,
    showstringspaces=false,
    showtabs=false,
    breakatwhitespace=false,
    breaklines=true,
    numbers=left,
    numberstyle=\tiny\color{jevcodegray},
    numbersep=5pt,
    frame=none,
    float=htbp,
    captionpos=b,
    aboveskip=3mm,
    belowskip=3mm,
    tabsize=2
}
\title{Prune First, Optimize Globally: Scalable Semantic Query Processing with \system{}}

\begin{document}

\author{Zhengle Wang}
\affiliation[obeypunctuation=true]{\institution{Purdue University}\city{}\country{}}
\email{wang7690@purdue.edu}
\author{Hanxu Yan}
\affiliation[obeypunctuation=true]{\institution{Purdue University}\city{}\country{}}
\email{hanxuyan888@gmail.com}
\author{Weizheng Wang}
\affiliation[obeypunctuation=true]{\institution{Purdue University}\city{}\country{}}
\email{weizheng060315@gmail.com}
\author{Kyoungmin Kim}
\affiliation[obeypunctuation=true]{\institution{KAIST}\city{}\country{}}
\email{kmkim@ldis.kaist.ac.kr}
\author{Fuheng Zhao}
\affiliation[obeypunctuation=true]{\institution{University of Utah}\city{}\country{}}
\email{fuheng.zhao@utah.edu}

\author{Chunwei Liu*}
\affiliation[obeypunctuation=true]{\institution{Purdue University}\city{}\country{}}
\email{chunwei@purdue.edu}

\date{September 2026}

\begin{abstract}

Semantic database systems extend SQL with foundation-model inference over unstructured data, but scaling mixed relational-semantic queries remains bottlenecked by a massive time-scale gap: relational operators run in nanoseconds to microseconds, whereas frontier LLMs take seconds per call at high monetary cost. Existing engines apply over-parameterized generative models to discrete relational predicates (Booleans, Enums, and Scores) and optimize semantic operators in isolation without global quality control.

We present \textbf{\system{}}, a scalable semantic database system that couples high-throughput, non-generative decision models with principled pruning and global optimization. Because decision models still lag relational operators and output uncalibrated raw scores, \system{} executes queries in three stages: (1)~Yannakakis-inspired relational reduction over the query skeleton to eliminate unqualified tuples before semantic evaluation; (2)~a reusable, proposition-based semantic index that derives record-level necessary conditions to screen candidates across queries and data snapshots; and (3)~a quality-aware global optimizer over Boolean query lineage that uses online {score-bin} calibration, batched inference, and selective frontier-LLM escalation to jointly minimize cost and latency under query-level precision and recall targets.

Evaluated on SemBench and two new workloads (Shelob-Maintenance and Shelob-Ops {built on TPC-DS}) against Palimpzest, LOTUS, and SEMA, \system{} achieves the lowest latency on all 21 SemBench queries ($56.8\times$--$82.4\times$ faster, $3.2\times$--$7.9\times$ cheaper, and highest mean quality at $0.858$). 
On Shelob---whose multi-join candidate spaces {reach over a billion} combinations and where baselines hit the $2{,}000$\,s timeout on most queries---\system{} 
completes all 27 query instances in $5.8$--$209.4$\,s with F1 scores of $0.77$--$1.00$.

\end{abstract}

\maketitle

\pagestyle{plain}

\input{01intro-chunwei}

\input{02overview}

\input{semantic-join}

\input{semantic-index}

\input{global-optimizer.cut.tex}

\input{shelob}

\input{04evaluation}

\input{07related}

\input{08conclusion}

\bibliographystyle{ACM-Reference-Format}
\bibliography{ref}
\end{document}

%% file: 01intro-chunwei.tex
\section{Introduction}
\label{sec:intro}

Recent breakthroughs in foundation models and Large Language Models (LLMs) have opened transformative opportunities for data analytics, enabling automated reasoning over unstructured text, multi-modal documents, and complex domain concepts~\cite{saeed2023querying, zhao2024hybrid, info_ret_2024, llm_survey_2025, liu2025variable}. To bring these capabilities directly to relational data practitioners, recent data management research has introduced declarative semantic database systems~\cite{palimpzestCIDR, lotus_2024, flock_2025, liskowski2026cortex}. Systems such as Palimpzest~\cite{palimpzestCIDR, abacus}, LOTUS~\cite{lotus_2024}, DocETL~\cite{docetl_2025}, and SEMA~\cite{qi2026sema} augment Structured Query Language (SQL) with first-class semantic operators, including semantic selections ($\sigma_{\text{sem}}$), joins ($\bowtie_{\text{sem}}$), projections ($\Pi_{\text{sem}}$), and aggregations ($\Gamma_{\text{sem}}$). By unifying relational algebra with model inference, semantic databases allow users to express complex analytical queries declaratively, inheriting core database principles such as data independence, logical optimization, and cost-based plan enumeration.

Despite their expressive power, existing semantic database engines face a severe \textbf{scalability wall}. Traditional relational operators (with hash joins, B-tree lookups, SIMD scans) execute at nanosecond-to-microsecond granularity~\cite{duckdb_2019, cstore_2005}. In stark contrast, invoking a frontier LLM requires hundreds of milliseconds to several seconds per tuple and incurs substantial monetary cost when querying cloud-hosted APIs~\cite{chen2023seed, liu2024declarative, liu2025palimpchat, zhao2026larch, liskowski2026compositional}. Evaluating mixed relational-semantic analytical queries---such as matching thousands of customer return reports against engineering rework bulletins while joining with relational product and order tables---rapidly exposes hundreds of thousands of candidate pairs, making full generative evaluation computationally and financially prohibitive. Prior systems have explored several mitigation strategies, including concurrent serving batching~\cite{lotus_2024, vllm}, physical model cascading~\cite{palimpzestCIDR, abacus}, prompt rewriting~\cite{docetl_2025}, approximate query processing~\cite{thalamusdb}, and lightweight proxy classifiers trained over precomputed embeddings~\cite{bigquery_proxy_2026}. Yet these approaches either remain bottlenecked by invoking large generative models on unpruned candidate spaces, or trade execution time for per-predicate proxy training and embedding storage without coordinating inference globally across multi-operator queries.

We argue that overcoming this scalability wall requires addressing two intertwined limitations. First, there is an {architectural mismatch} between general-purpose generative LLMs and discrete relational predicates. Most relational semantic operators require strictly typed decisions rather than open-ended prose: a filter evaluates a {Boolean} predicate, a join tests {binary compatibility}, a classification selects from a finite {Enum}, and a ranking computes a scalar {Score}. Even when generative LLMs are constrained to emit a single token or expose answer-token logits, they still pay frontier-scale model compute per decision, exhibit limited throughput for massively parallel pair scoring, produce poorly calibrated (often overconfident) probabilities, and can still emit malformed or non-conforming outputs. Second, existing engines largely optimize semantic operators \emph{in isolation}: they miss opportunities to prune structurally unsupported tuples across mixed relational-semantic query plans, fail to reuse record-level semantic evidence across pairs and repeated queries, and lack query-level control over which remaining judgments actually affect the final output quality.

A promising foundation for resolving this mismatch is the recent emergence of compact, non-generative ``System One'' decision models across both commercial offerings~\cite{typesafe_jev_2026, liquid_d1_2026, microsoft_decision1_2026, openai_decisions_2026} and open-weight or teacher-distilled approaches~\cite{duan2026general, wu2026decisionrank}. Through specialized training and distillation from larger generative teachers~\cite{wu2026decisionrank}, these models replace autoregressive text generation with single-pass evaluation, natively emitting strictly typed outputs and continuous scores---covering binary judgments, categorical choices, and ordinal ratings---at high parallel throughput and a fraction of frontier-LLM cost~\cite{jev_in_the_wild_2026}. While early applications have explored deploying decision models within autonomous agentic workflows (e.g., agent routing and ticket dispatching)~\cite{jev_in_the_wild_2026}, agentic workloads frequently demand open-ended conversational generation and complex format synthesis, where decision-only models struggle. Conversely, \textbf{semantic databases present an ideal match for decision models}: semantic queries require precisely the low-latency, typed determinations these models natively supply, and unlike embedding-based proxy classifiers~\cite{bigquery_proxy_2026}, they operate zero-shot without requiring per-predicate proxy training before execution.

Yet fast decision models alone do not solve scalable semantic query processing; two fundamental gaps remain. \emph{First, a persistent time-scale gap motivates pruning first.} Although a decision model cuts per-call latency by roughly two orders of magnitude relative to a frontier LLM (from seconds down to roughly $100$\,ms), it remains many orders of magnitude slower than a nanosecond-to-microsecond relational operator. Even with aggressive batching and concurrency (e.g., packing 100 evaluations per request across 64 parallel workers), decision-model inference still trails the relational engine by roughly three orders of magnitude---making each semantic decision cheap, but not free. Eliminating candidates \emph{before} any model sees them is therefore essential. \emph{Second, score miscalibration and multi-operator dependencies motivate optimizing globally over quality, cost, and latency.} Both recent benchmarks~\cite{duan2026general} and our own measurements show that raw decision scores are not reliably calibrated against a target reasoning LLM (e.g., on Shelob-Ops, pairs scoring in $[0.5, 0.6]$ under Jev~\cite{typesafe_jev_2026} receive an LLM ``yes'' only $3\%$ of the time), so relying on raw scores with fixed thresholds risks severe accuracy loss on nuanced predicates.
Moreover, in mixed relational-semantic queries, a single semantic judgment can affect multiple output tuples or render downstream checks unnecessary, and dispatching concurrent LLM batches trades off monetary API cost against end-to-end waiting time. Achieving target query-level precision and recall at minimal cost and latency therefore requires a global optimizer that coordinates batched inference and selective LLM escalation across the entire query.

In this paper, we present \textbf{\system{}}, a scalable semantic database system built around this \emph{prune first, optimize globally} principle, supporting multiple non-generative decision-model backends alongside selective frontier-LLM escalation. Specifically, we make the following contributions:

\begin{itemize}[leftmargin=*]
    \item \textbf{Relational-Aware Candidate Reduction (\S\ref{sec:relational-reduction}):} We design a Yannakakis-inspired semijoin reduction framework that partitions mixed queries into relational components and eliminates structurally unsupported tuples before semantic evaluation, shrinking candidate spaces without eagerly materializing full multiway joins.

    \item \textbf{Reusable Proposition-Based Semantic Indexing (\S\ref{sec:semantic-index}):} Building on a \emph{Semantic Bloom Filter} abstraction for conservative screening across latent semantic edges, we realize a reusable semantic index that decouples record-specific necessary requirements from shared, record-level proposition judgments. By shifting screening from quadratic candidate pairs to linear distinct records and persisting both components as index state, \system{} enables cross-query reuse and incremental maintenance across evolving data snapshots while leaving surviving candidates to global optimization.

    \item \textbf{Quality-Aware Global Optimization (\S\ref{sec:global-optimizer}):} We formulate remaining semantic execution as quality-constrained adaptive evaluation over shared Boolean query lineage, {building on our earlier formulation of query-level quality targets~\cite{kim2026plans} and} inspired by stochastic Boolean function evaluation (SBFE)~\cite{deshpande2016sssc} and limited-adaptivity stochastic submodular set cover (SSSC)~\cite{agarwal2019limited}. Combining online {score-bin} calibration with batched parallel scheduling, our global controller jointly minimizes monetary cost and elapsed latency while meeting query-level precision and recall targets---scaling expensive LLM escalation with genuine uncertainty rather than raw table size.

\item \textbf{Shelob Benchmark and Comprehensive Evaluation (\S\ref{sec:shelob}, \S\ref{sec:eval}):} 
We introduce two analytical workloads built on TPC-DS (\emph{Shelob-Maintenance} and \emph{Shelob-Ops}) whose multi-join candidate spaces reach over a billion combinations (up to $40.6\text{M}$ in 3-way joins and $1.02\text{B}$ in 4-way joins at tier~S), and evaluate \system{} against LOTUS~\cite{lotus_2024}, Palimpzest~\cite{palimpzestCIDR}, and SEMA~\cite{qi2026sema}. On SemBench~\cite{lao2025sembench}, \system{} achieves the lowest latency on all 21 queries ($56.8\times$--$82.4\times$ faster, $3.2\times$--$7.9\times$ cheaper, and highest mean quality at $0.858$ with Jev, while achieving the lowest total cost with \texttt{d1.2-ultra}). \system{} completes all 27 Shelob query instances in $5.8$--$209.4$\,s with $0.77$--$1.00$ F1---with semantic indexing pruning $68.8\%$--$86.4\%$ of pairs at under $2.9\%$ match loss---whereas existing baselines time out at $2{,}000$\,s on most multi-stage and S-tier queries.

\end{itemize}

%% file: 02overview.tex
\section{System Overview}
\label{sec:overview}
\begin{figure*}[t]
    \centering
    \includegraphics[width=\textwidth]{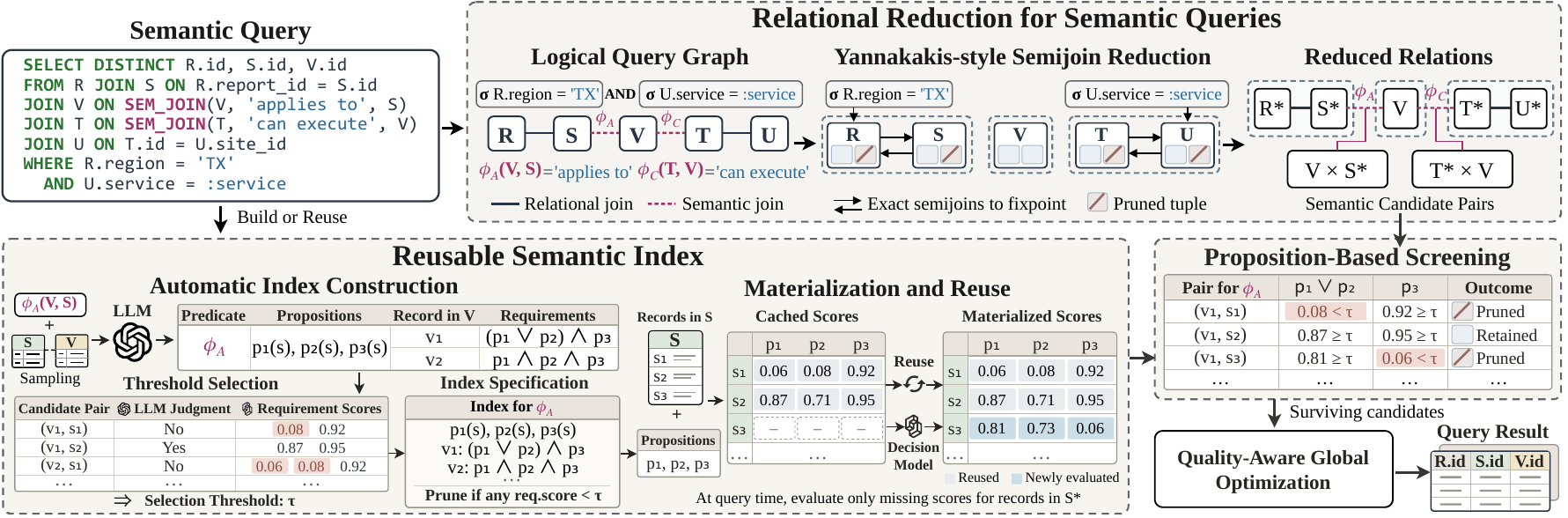}

   \caption{Overview of \system{}.
   }
    \label{fig:overview}
\end{figure*}

\system{} supports general semantic SQL operators---including filters, classification, ranking, and joins---by inheriting the relational-semantic algebra mapping of JEVDB~\cite{wang2026jevdb}, which maps semantic predicates directly onto typed, single-pass decision primitives (binary judgments, categorical choices, and ordinal scores). On top of this execution layer, \system{} processes mixed queries through a three-stage pipeline of relational reduction (\S\ref{sec:relational-reduction}), reusable semantic indexing (\S\ref{sec:semantic-index}), and quality-aware global optimization (\S\ref{sec:global-optimizer}). While all three stages apply to semantic filters as well as joins (e.g., pruning input tuples before a semantic filter or jointly optimizing filters and joins over shared lineage), we illustrate the end-to-end flow in Figure~\ref{fig:overview} using a simplified form of \emph{Shelob-Maintenance Q5} (\S\ref{sec:shelob}) as our running example throughout Sections~\ref{sec:relational-reduction}--\ref{sec:global-optimizer} because its multi-join structure exercises every component simultaneously:
\begin{equation}
R \bowtie_{R.\mathit{report\_id}=S.\mathit{id}} S \bowtie_{\phi_A} V \bowtie_{\phi_C} T \bowtie_{T.\mathit{id}=U.\mathit{site\_id}} U,
\label{eq:running-example}
\end{equation}
returning distinct $(R.\mathit{id},S.\mathit{id},V.\mathit{id})$ for a requested region and service.
As in Figure~\ref{fig:overview}, $R, S, V, T, U$ are the tables $\mathit{Return}$, $\mathit{Report}$, $\mathit{Plan}$, $\mathit{Site}$, and $\mathit{Service}$, and $\phi_A(V,S)$ (\texttt{`applies to'}) and $\phi_C(T,V)$ (\texttt{`can execute'}) are the semantic join predicates. We write $r, s, v, t, u$ for a tuple of the corresponding table.

Given this query, \system{} first isolates the relational components ($\{R,S\}$, $\{V\}$, $\{T,U\}$) and runs exact Yannakakis-style semijoins to fixpoint, yielding reduced relations $R^*, S^*, V, T^*, U^*$ and shrinking candidate pairs to $V \times S^*$ and $T^* \times V$ before any model is called. Next, for each semantic predicate (illustrated for $\phi_A$), a reusable semantic index maintains a shared vocabulary of record-level propositions ($p_1, p_2, p_3$), per-plan requirements, and a rejection threshold $\tau$. At query time, \system{} reuses scores already present in the \emph{Cached Scores} table ($s_1, s_2$) and invokes a fast decision model only for missing entries ($s_3 \in S^*$). To screen each candidate pair $(v,s) \in V \times S^*$, \system{} combines report $s$'s proposition scores according to plan $v$'s requirements and prunes the pair if any requirement score falls below $\tau$ (e.g., pruning $(v_1,s_1)$ and $(v_1,s_3)$ while retaining $(v_1,s_2)$). Finally, the global optimizer scores surviving candidates with a decision model and uses query lineage to selectively escalate uncertain judgments to a frontier LLM until query-level precision and recall targets are met.

%% file: semantic-join.tex
\section{Relational Candidate Reduction}
\label{sec:relational-reduction}

A mixed relational-semantic query engine can exploit
constraints across the entire query graph to prune
unsupported tuples. For acyclic joins with known matching
keys, Yannakakis-style semijoin reduction~\cite{yannakakis, bernstein1981power, Bernstein_reduction}
eliminates every tuple that cannot participate in the
final join result, offering a principled foundation for
holistic reduction. Semantic edges, however, introduce
a different cost structure: their matching pairs are
unknown in advance and must be discovered through model
inference that is orders of magnitude slower and costlier
than relational operations. Propagating reductions across
semantic edges therefore involves both inference and
repeated relational state updates. \system{} first
exploits exact, inexpensive relational constraints to
shrink the inputs to downstream semantic joins and filters.

\subsection{Exploiting the Relational Skeleton}
\label{sec:relational-skeleton}

Consider a conjunctive mixed relational-semantic query
over base relations $R_1,\ldots,R_n$. Before output
projection, the query can be 
\begin{equation}
    Q = \sigma_{\phi_{\mathrm{rel}} \land \phi_{\mathrm{sem}}}
    \left(\prod_{i=1}^{n} R_i\right),
\end{equation}
where $\phi_{\mathrm{rel}}$ and $\phi_{\mathrm{sem}}$
denote the conjunctions of relational and semantic
predicates, respectively. Removing the semantic edges
from the query graph (Figure~\ref{fig:overview}) partitions it into
connected relational components, which we collectively
call the relational skeleton.

In our running example (Eq.~\ref{eq:running-example}), removing $\phi_A$ and
$\phi_C$ yields three relational components:
$\{R,S\}$, $\{V\}$, and $\{T,U\}$.
Any report without a matching return in the requested
region, or any site without a requested service, cannot
contribute to the final result regardless of the outcomes
of $\phi_A$ and $\phi_C$. More generally, because every
output tuple must satisfy both $\phi_{\mathrm{rel}}$
and $\phi_{\mathrm{sem}}$, eliminating tuples without
relational support is sound independently of semantic
evaluation.

For each relational component $C$, let $J_C$ be the
join of its relations under the corresponding
relational predicates. For an acyclic component of inner
joins, classical Yannakakis reduction achieves full
reduction via bottom-up and top-down semijoin passes.
Under set semantics, each reduced relation
$R_i^*$ ($R_i \in C$) satisfies
\begin{equation}
    R_i^* =
    \operatorname{proj}_{\operatorname{sch}(R_i)}(J_C),
\end{equation}
where $\operatorname{proj}_{\operatorname{sch}(R_i)}$
projects onto the attributes of $R_i$.
Every surviving tuple therefore participates in at least
one result tuple of $J_C$, and replacing each base
relation with $R_i^*$ preserves the exact result of
the mixed query.

\subsection{From Reduction to Semantic Execution}
\label{sec:reduction-to-semantic}

The reduced relations directly restrict the candidate
space of downstream semantic operators. In Figure~1,
relational reduction shrinks the candidate pairs for
$\phi_A$ from $V \times S$ to $V \times S^*$, and those
for $\phi_C$ from $T \times V$ to $T^* \times V$.
When the inputs to a semantic join are also connected
by relational predicates, candidate generation further
enforces these predicates.

\system{} implements relational reduction using exact
semijoins over supported inner equijoin conditions.
Rather than constructing an explicit join tree, the
runtime iteratively applies semijoins across relational
edges until reaching a fixpoint. For acyclic inner-join
components, this procedure achieves the same full
reduction as classical two-pass Yannakakis.

This staged strategy separates deterministic relational
reduction from semantic inference. Extending reduction
across semantic edges would require repeated propagation
as new judgments arrive during asynchronous inference
rounds. We leave cost-based interleaved relational-semantic
reduction to future work.

%% file: semantic-index.tex
\section{Reusable Semantic Index}
\label{sec:semantic-index}

Yannakakis-style reduction exploits explicit relational
constraints to eliminate tuples that cannot contribute to
query results. However, the remaining semantic join edges
still involve latent relationships that require semantic
inference over candidate pairs.

Beyond similarity- and relevance-based matching, many
practical semantic joins express domain-specific
relationships. In our running example, $\phi_A(v,s)$
determines whether a rework plan $v\in V$ applies to a
defect report $s\in S$, while $\phi_C(t,v)$ determines
whether a site $t\in T$ can carry out the plan.
Evaluating these relationships requires interpreting
conditions, scope, and evidence across records.

An important property of such predicates is that they often
imply necessary conditions that are simpler than the
complete semantic judgment. For example, a rework plan
may apply only to specific failure modes, storage conditions,
and design versions. While determining its applicability
requires reasoning over both records, checking whether a
report describes a particular storage condition is a simpler
record-level proposition. Different plans may impose
different combinations of such conditions, yet the same
proposition on a report can be evaluated once and shared
across plans. A candidate pair can be eliminated if any
of its necessary requirements is violated.

Our earlier work introduced Semantic Bloom Filters
(SBFs)~\cite{wang2026jevdb} to exploit registered necessary
conditions for tuple- and pair-level reduction.
\system{} builds on this abstraction with a reusable
semantic index that separates record-specific requirements
from shared proposition scores. By materializing
and maintaining these scores across queries and
data versions, the index reduces the number of full
semantic predicate evaluations required from the
decision model and downstream LLMs.

\subsection{Proposition-Based Semantic Index}
\label{sec:semantic-index-definition}

We define a \emph{proposition} $p$ as a Boolean
predicate on an individual record $x$, with truth
value $p(x)\in\{0,1\}$. For example, ``the report
describes a defect occurring during humid storage''
is a proposition that can be evaluated independently
of any rework plan. Given $p$ and $x$, a decision
model produces a score $\pi_p(x)\in[0,1]$ indicating
how strongly the record supports the proposition.
As shown in Figure~\ref{fig:overview}, the \emph{index specification}
maintains a shared proposition vocabulary, record-specific
requirements, and screening rules; the
\emph{materialized scores} are indexed by
record--proposition pairs.

\noindent\textbf{Necessary requirements.}
Consider $\phi_A(v,s)$, where $v\in V$ is a plan
record and $s\in S$ is a report record.
For this predicate, let $\mathcal{D}(v)$ denote the
necessary requirements extracted from the content of
plan $v$. Each requirement $D\in\mathcal{D}(v)$ is a
set of alternative propositions on reports, at least
one of which must hold. All requirements must be
satisfied for a match. Valid necessary requirements satisfy
\begin{equation}
\phi_A(v,s)=1 \implies
\bigwedge_{D\in\mathcal{D}(v)}
\left(\bigvee_{p\in D}p(s)\right).
\label{eq:index-necessary}
\end{equation}

To instantiate the example in Figure~1, let $p_1$, $p_2$, and
$p_3$ state that a report describes air leakage,
liquid leakage, and humid storage, respectively.
Plan $v_1$ requires either leakage mode or during humid
storage, giving $D_1=\{p_1,p_2\}$, $D_2=\{p_3\}$,
and $\mathcal{D}(v_1)=\{D_1,D_2\}$.
Its necessary condition on report $s$ is
$(p_1(s)\lor p_2(s))\land p_3(s)$.
Figure~\ref{fig:overview} also shows a plan $v_2$ requiring all three
propositions. Both plans refer to the same proposition
scores on a given report, despite imposing different
requirements. Failing a valid necessary requirement
rules out a match; satisfying all requirements does
not establish the plan's applicability.

\noindent\textbf{Proposition-based screening.}
For a requirement $D$, we aggregate its proposition
scores on a record $x$ into a \emph{requirement score}:
\begin{equation}
m_D(x)=\max_{p\in D}\pi_p(x).
\label{eq:index-retention}
\end{equation}
To screen $(v,s)$, \system{} combines the materialized
scores on $s$ according to the requirements in
$\mathcal{D}(v)$, without evaluating the full semantic
predicate.
When all alternatives have usable scores and
$m_D(s)$ falls below a rejection threshold $\tau$,
the requirement is treated as refuted.
A pair is screened out if any requirement is refuted.
For example, Figure~1 gives
$m_{D_1}(s_1)=\max(0.06,0.08)=0.08<\tau$,
which rejects $(v_1,s_1)$.
Missing or unresolved scores cannot by themselves
justify rejection.

The requirement-bearing side is determined by the
predicate's semantics. For $\phi_C(t,v)$, plan $v$
specifies execution requirements evaluated as
propositions on site $t$; these differ from the
applicability requirements used by $\phi_A(v,s)$.
For predicates requiring agreement on a shared attribute
(e.g., the affected component), \system{} uses proposition
scores on both records and rejects a pair only when
every possible common value is ruled out.

These screening rules instantiate the pairwise form
of semantic Bloom filtering over a reusable, factorized
representation of semantic requirements.
Since both the automatically derived conditions and
the proposition scores may be imperfect, the
resulting reduction is approximate.

\subsection{Automatic Index Construction}
\label{sec:semantic-index-construction}

\system{} constructs an index specification from a
semantic predicate, its relational context, and sampled
records (Figure~\ref{fig:overview}). First, a reasoning LLM extracts
candidate requirements from individual requirement-bearing
records and consolidates their propositions into a shared
vocabulary. Second, these requirements are validated
against LLM judgments on sampled candidate pairs.
Third, the decision model evaluates propositions on
sampled records, and rejection thresholds are selected
by comparing the resulting requirement scores with
sampled LLM judgments.

\noindent\textbf{Computational Complexity.}
Decoupling proposition evaluation from record-specific
requirements allows each score $\pi_p(s)$ to be shared
across plans. Let $C$ denote the candidate pairs after
relational reduction and $\mathcal{M}$ the distinct
records requiring additional proposition evaluations.
With a bounded proposition vocabulary and an existing
index specification, the model-evaluation workload is
$O(|\mathcal{M}|+\sigma|C|)$ rather than $O(|C|)$ full
predicate scores, where $\sigma$ is the fraction of
retained candidates. The cost of probing the index is
accounted for separately below.

\noindent\textbf{Cost Trade-off.}
Indexing introduces an upfront construction cost
and additional record-level inference. Let $B$ denote
the cost of producing the index specification,
$c_r$ the average cost of computing missing proposition scores on a record, and $c_s$ the
average cost of a full semantic judgment.
For an index specification reused across $k$ executions,
the amortized construction cost is $B/k$.
Assuming full evaluation of the surviving candidates,
the cost of an execution is
\begin{equation}
C_{\mathrm{index}} \approx
\frac{B}{k} + |\mathcal{M}|c_r +
C_{\mathrm{probe}} + \sigma |C|c_s,
\label{eq:index-cost}
\end{equation}
where $C_{\mathrm{probe}}$ denotes the cost of screening
the candidate pairs. Indexing is beneficial when the
inference savings on rejected pairs exceed the
amortized construction, proposition evaluation, and
probing costs. Cross-workload reuse amortizes
specification construction, while reuse of materialized
scores reduces the number of missing proposition
scores across queries and data versions.

\subsection{Materialization and Reuse}
\label{sec:semantic-index-reuse}

Materialization evaluates and stores missing proposition
scores under an existing specification. In Figure~\ref{fig:overview},
scores for $s_1$ and $s_2$ are reused from the cache,
while the decision model supplies missing scores for
$s_3\in S^*$. These scores are then combined with each
plan's requirements to screen candidate pairs.
The specification and scores can be reused across
workloads and data versions.

\noindent\textbf{Cross-workload Reuse.}
Different queries may evaluate the same semantic predicate
under different relational constraints. In our running
example, changing filters on $R$ may change the reports
in $S^*$ and thus the candidates $V\times S^*$ for
$\phi_A$, without changing the predicate itself.
Both the index specification and previously materialized
proposition scores can be reused across these queries.
During query execution, \system{} evaluates only missing
proposition scores and applies the screening rules to
the current candidate set.

\noindent\textbf{Cross-version Reuse.}
When the underlying data changes, \system{} reuses the
index at record granularity. Requirements extracted from
unchanged records are preserved, while new or modified
requirement-bearing records are processed incrementally.
Similarly, previously computed decision model scores are
reused when the record content, proposition, and model
configuration remain unchanged. A new plan that uses
existing propositions can reuse previously materialized
scores on reports; new propositions or modified reports
require additional proposition evaluations only where needed. Thus,
updating an index primarily incurs inference on newly
introduced or invalidated information, rather than
recomputing all proposition scores.

\noindent\textbf{Revalidation and Execution.}
The effectiveness of a necessary condition may change
with the candidate distribution. \system{} therefore
separates previously derived requirements from those
currently enabled for pruning. When an index is reused
over a new dataset or candidate population, \system{} revalidates candidate requirements using sampled
LLM judgments and updates their rejection thresholds.
Previously inactive requirements can also be reconsidered
without repeating extraction. The enabled conditions
are compiled into compatibility checks over the
materialized scores.

Although we focus on semantic joins, the same index
abstraction extends to unary semantic filters, where
necessary requirements can be derived from the filter
predicate itself rather than from a second record.
Materialized proposition scores can then be reused to
screen records before full predicate evaluation.

After index-based screening, surviving instances of the
original semantic predicates, such as $\phi_A(v,s)$,
pass to the global optimizer (Section~\ref{sec:global-optimizer}).
It obtains decision-model scores for these predicates
and uses query lineage to coordinate selective LLM
evaluation under query-level quality targets.

%% file: global-optimizer.cut.tex
\section{Quality-Aware Global  Optimization}

\label{sec:global-optimizer}

\begin{figure*}[t]
  \centering
  \includegraphics[width=\textwidth]{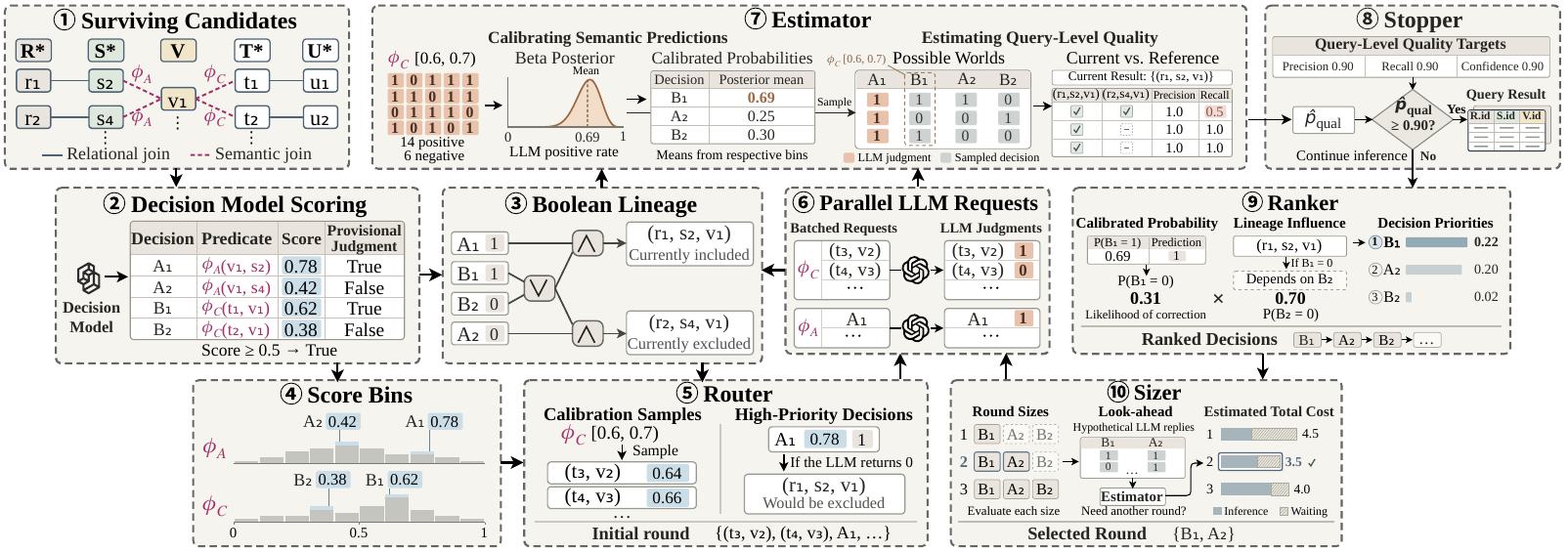}
  \caption{Quality-aware global optimization{ on the running example. $A_1,A_2$ and $B_1,B_2$ are four of the remaining decisions of $\phi_A$ and $\phi_C$. The text refers to the circled numbers.}}
  \label{fig:global-inference}
\end{figure*} 
Relational reductions and semantic indexes eliminate many unnecessary semantic predicate evaluations. Two opportunities arise to reduce inference further. First, resolving a semantic decision may render other decisions unnecessary due to their dependencies in the query. {For example, if an output requires $X\land(Y_1\lor Y_2)$, the judgment $X=0$ makes both $Y_1$ and $Y_2$ unnecessary, and $Y_1=1$ makes $Y_2$ unnecessary.} Second, the query result may already satisfy the user's quality targets without resolving every remaining decision. 

\noindent\textbf{Execution model.}
{Figure~\ref{fig:global-inference} shows the whole process. Each evaluation of a semantic predicate that remains after \S\ref{sec:relational-reduction} and \S\ref{sec:semantic-index} is one \emph{decision} (\ding{172}). The decision model scores every decision, and a score at or above the predicate threshold (0.5 by default) gives its \emph{provisional judgment} (\ding{173}).} 
{The lineage records which decisions each output tuple depends on (\ding{174}), so the current query result can be computed at any time from LLM judgments where they exist and provisional judgments elsewhere.}

{Which decisions the LLM judges is chosen by a \emph{controller} with five components (\ding{176}, \ding{178}--\ding{181}). The controller works in \emph{rounds}. In a round, it selects a set of decisions, packs them into LLM requests that run in parallel (\ding{177}), and collects the replies. The Router builds the first round: a random sample for calibration and a limited number of high-priority decisions, ranked with the raw scores before calibration (\ding{175}, \ding{176}). After each round, the controller uses the new judgments to simplify the lineage and skips unresolved decisions that can no longer affect any output. Then the Estimator computes the probability that the current result meets the quality targets (\ding{178}). If this probability is high enough, the Stopper returns the result (\ding{179}). Otherwise, the Ranker orders the unresolved decisions by the expected benefit of an LLM judgment (\ding{180}), the Sizer chooses how many of them form the next round (\ding{181}), and the loop repeats. If the Ranker assigns no positive priority and the targets are still not met, the controller sends remaining decisions that can affect the result.}

\subsection{From Queries to Boolean Lineage}
\label{sec:opt-lineage}

{The controller needs the query result repeatedly: after each round and for every hypothetical LLM judgment set it considers. To avoid re-running the joins, \system{} runs the relational part once and records, for each candidate output tuple, which decisions it depends on. This record is the tuple's Boolean lineage.}

\noindent\textbf{Semantic decisions.}
Let $\mathbf X=(X_1,\ldots,X_n)$ denote the semantic decisions remaining after relational and index-based reductions. Each $X_i\in\{0,1\}$ represents the LLM's {judgment of} a semantic predicate on a specific input, such as a tuple in a semantic filter or a tuple pair in a semantic join. It is unknown until the LLM judges that input. Repeated occurrences of the same predicate on the same input share one variable and reuse its inference result.

\noindent\textbf{Constructing query lineage.}
{A \emph{witness} of an output tuple is a combination of one tuple from each relation that satisfies all relational predicates and projects to that output tuple. In Figure~\ref{fig:global-inference}\ding{172}, the output tuple $o_1=(r_1,s_2,v_1)$ has two witnesses, $(r_1,s_2,v_1,t_1,u_1)$ and $(r_1,s_2,v_1,t_2,u_2)$, one for each site that offers the requested service. Which witnesses exist is certain, because relational predicates are evaluated exactly: a site without the requested service appears in no witness. Only the semantic predicates are uncertain. The first witness produces $o_1$ only if the decisions $A_1$ for $\phi_A(v_1,s_2)$ and $B_1$ for $\phi_C(t_1,v_1)$ are true, and the second only if $A_1$ and $B_2$ for $\phi_C(t_2,v_1)$ are true. Hence $o_1$ is in the result exactly when $\Phi_{o_1}=(A_1\land B_1)\lor(A_1\land B_2)=A_1\land(B_1\lor B_2)$ is true. Likewise, $\Phi_{o_2}=A_2\land(B_1\lor B_2)$ for $o_2=(r_2,s_4,v_1)$.}

{In general, for a positive conjunctive query, the lineage $\Phi_o(\mathbf X)$ of a candidate output tuple $o$ is the disjunction, over the witnesses of $o$, of the conjunction of the decisions that each witness requires.} Conditions such as \texttt{NOT EXISTS} introduce negation into the lineage. 
{{Lineage is an AND/OR formula like Eq.~\ref{eq:index-necessary}, but the two differ.} A requirement is a necessary condition for one pair, written over propositions on a single record. Lineage is written over the decisions of the original predicates and states exactly when an output tuple is in the result.}

\subsection{Estimating Query-Level Quality}
\label{sec:opt-quality}

Predicate-level accuracy does not directly 
translate into query-level quality, as semantic errors propagate through relational operators~\cite{kim2026plans}. 
{In Figure~\ref{fig:global-inference}, an error on $A_1$ can affect only $o_1$ (wrongly returned or missing), whereas an error on $B_1$ can affect both $o_1$ and $o_2$; if $B_1$ is true, an error on $B_2$ affects neither.} We therefore estimate the quality of the current query result using the Boolean lineage.

\noindent\textbf{Current and reference results.}
At any stage of execution, evaluating the lineage with available LLM judgments and provisional judgments from the decision model produces the current query result, denoted by $\widehat Q$. The reference result, denoted by $Q(\mathbf X)$, is the result obtained if all semantic decisions in the reduced lineage were evaluated by the LLM. Our precision and recall targets are defined relative to this reference. 

Since some LLM judgments are still unknown, the reference result is not fully determined. Each possible assignment of the unresolved decisions defines a possible \emph{world}, which determines a possible reference result through the lineage. {In Figure~\ref{fig:global-inference} (\ding{178}), the LLM has judged $A_1=1$, and the provisional judgments are $B_1=1$, $A_2=0$, and $B_2=0$, so the current result is $\{o_1\}$. In a world with $B_1=1$ and $A_2=1$, the reference result is $\{o_1,o_2\}$, and the current result has precision 1 and recall 0.5.}

\noindent\textbf{Calibrating semantic predictions.}
\label{sec:calibration}
Since raw decision model scores do not necessarily represent the probability of a positive LLM judgment, \system{} calibrates them using a small sample of LLM judgments.
To share calibration evidence among {decisions} with similar scores, \system{} partitions the score range of each semantic predicate into bins and randomly samples {decisions} from each bin {(\ding{175}; \S~\ref{sec:eval} gives the sizes)}.

{For each bin, the controller estimates the bin's positive rate, the fraction of its decisions that the LLM judges true. It keeps a Beta posterior over this rate, the standard model for a rate observed through yes/no samples~\cite{gelman2013bda}. With the Jeffreys prior~\cite{brown2001interval}, $a$ positive and $b$ negative judgments give $\mathrm{Beta}(a+\tfrac12,b+\tfrac12)$; the 14 positive and 6 negative judgments in Figure~\ref{fig:global-inference} give a mean of $14.5/21=0.69$. For an unresolved decision $X_i$, let $q_i$ be the posterior mean of its bin. The LLM then disagrees with a provisional judgment of false with probability $q_i$, and with a provisional judgment of true with probability $1-q_i$.}
{The posterior uses only this random sample, so the bin rates do not depend on which decisions later rounds select}.

Let $\mathcal H$ denote the current execution state, including decision model scores, calibration samples, and completed LLM judgments. The calibrated posteriors and observed judgments define a belief distribution $q_{\mathcal H}(\mathbf X)$ over the semantic decisions, with completed judgments fixed to their observed values.

\noindent\textbf{Estimating query-level quality.}
The Estimator generates possible worlds by first sampling a positive rate for each score bin and then sampling the unresolved decisions conditionally on these rates.
 Given precision and recall targets $P_0$ and $R_0$, the controller estimates the probability that the current result satisfies both targets:
\begin{equation}
\label{eq:joint-quality}
\begin{aligned}
\widehat p_{\mathrm{qual}}(\mathcal H)
\approx
\Pr_{\mathbf X\sim q_{\mathcal H}}\big[\,&
  \mathrm{Prec}(\widehat Q_{\mathcal H},Q(\mathbf X))
  \ge P_0\\
  &\land\;
  \mathrm{Rec}(\widehat Q_{\mathcal H},Q(\mathbf X))
  \ge R_0\big].
\end{aligned}
\end{equation}
The Estimator compares the current result $\widehat Q_{\mathcal H}$ against 400 sampled reference results and computes the fraction of worlds in which both targets are satisfied. The controller can stop when $\widehat p_{\mathrm{qual}}(\mathcal H)\ge 1-\delta$, where $1-\delta$ is the required posterior confidence {(\ding{179})}.

\noindent\textbf{Quality assurance.}
The estimated confidence is conditional on the calibration model, which assumes that decisions within a score bin share a common positive rate and are conditionally independent given that rate.
End-to-end quality further depends on errors introduced by earlier probabilistic pruning {(\S~\ref{sec:semantic-index})}. {The targets are defined over the candidates that survive it; Table~\ref{tab:maintenance-xs-index-evaluation} reports the resulting match loss and F1 loss.}

\subsection{Quality-Constrained Inference Planning}
\label{sec:opt-formulation}

\noindent\textbf{Optimization objective.}
{We describe the controller by a \emph{policy} $\pi$: a rule that, given the execution state $\mathcal H$, either selects the decisions of the next round or stops. 
} Let $C(\pi)$ denote the total monetary inference cost, including calibration judgments, and $T(\pi)$ the elapsed execution time. Our objective is
\begin{equation}
\label{eq:global-opt-objective}
\begin{aligned}
\min_{\pi}\quad&
    \mathbb E[C(\pi)]
    +\lambda\,\mathbb E[T(\pi)]\\
\text{s.t.}\quad&
    \widehat p_{\mathrm{qual}}(\mathcal H_{\mathrm{stop}})
    \ge 1-\delta,
\end{aligned}
\end{equation}
where $\mathcal H_{\mathrm{stop}}$ is the execution state at termination and $\lambda$ specifies the monetary value of reducing latency.

\noindent\textbf{Connection to stochastic Boolean evaluation.}
{With a single Boolean output that must be determined with certainty ($P_0=R_0=1$, $\delta=0$), independent decisions with known probabilities, rounds of size one, and $\lambda=0$, this problem becomes stochastic Boolean function evaluation (SBFE)~\cite{deshpande2014sbfe,deshpande2016sssc}, which we discuss in \S~\ref{sec:related}.} Our formulation extends this setting to multiple query outputs and approximate quality targets~\cite{kim2026plans}, while additionally accounting for parallel inference and nonuniform request durations.

\subsection{Adaptive Inference Execution}
\label{sec:opt-controller}

Rather than searching complete adaptive policies, \system{} decomposes inference planning into decision {ranking} and round sizing.

\noindent\textbf{Decision {ranking}.}
The Ranker {orders} unresolved decisions according to their potential contribution to the query-level quality targets. {Let $\hat{x}_i$ be the provisional judgment of $X_i$.} The Ranker assigns a priority of the form~\cite{kim2026plans}
\begin{equation}
\label{eq:decision-priority}
r_i =
\begin{cases}
q_i \cdot \Delta_i^{R}, & \hat{x}_i=0,\\
(1-q_i)\cdot \Delta_i^{P}, & \hat{x}_i=1.
\end{cases}
\end{equation}
{The first factor is the probability that the LLM overturns the provisional judgment. The second factor is the expected number of output tuples whose membership in the reference result depends on $X_i$. Without negation in the lineage, a decision that is provisionally false but in fact true can only establish output tuples, so judging it protects recall ($\Delta_i^{R}$). A decision that is provisionally true but in fact false can only invalidate output tuples that the current result returns, so judging it protects precision ($\Delta_i^{P}$). In Figure~\ref{fig:global-inference} (\ding{180}), $B_1$ is provisionally true with $q=0.69$, so the LLM overturns it with probability $0.31$. In that case $o_1$ is in the reference result only if $B_2$ is true, so $\Delta^{P}=\Pr[B_2=0]=0.70$ and the priority of $B_1$ is $0.31\times 0.70=0.22$. A term is used only while its target is not yet met at confidence $1-\delta$.}

\noindent\textbf{Look-ahead round sizing.}
Given the ranked decisions, the Sizer determines how many to evaluate in the next round {(\ding{181}). For a candidate size $k$, it asks whether judging the top $k$ decisions would be enough to stop. The judgments are not known yet, so the Sizer draws them from the calibrated probabilities and lets the Estimator check the stopping rule as if the LLM had returned them.
 The estimated total cost of size $k$ adds the cost of its judgments, the price of the time the round takes, and the expected cost of a follow-up round. The Sizer selects the size with the lowest total: size 2 in Figure~\ref{fig:global-inference}, with 3.5 against 4.5 and 4.0.}

\system{} estimates the duration of a round using a request latency model fitted to completed requests from the current query.

\begin{table}[htbp]
\centering
\caption{Dataset and query characteristics of Shelob.}
\vspace{-3pt}
\label{tab:shelob-stats}
\footnotesize
\setlength{\tabcolsep}{2pt}
\begin{tabular*}{\columnwidth}{@{\extracolsep{\fill}}l*{7}{c}@{}}
\toprule
 & \multicolumn{2}{c}{Dataset} & \multicolumn{2}{c}{Candidate tuples}
 & \multicolumn{3}{c}{Queries} \\
\cmidrule(lr){2-3}\cmidrule(lr){4-5}\cmidrule(l){6-8}
Workload & \#Tables & \#Docs & Min & Max & Total & Mixed & Multi-SJ \\
\midrule
Maintenance XS & 14 & 2{,}131 & 18{,}792 & 79.2M & 9 & 6 & 7 \\
Maintenance S & 14 & 6{,}264 & 19{,}944 & 1.02B & 9 & 6 & 7 \\
Ops & 22 & 21{,}993 & 888 & 131.2K & 9 & 8 & 3 \\
\bottomrule
\end{tabular*}
\end{table}

%% file: shelob.tex
\section{Shelob: A Benchmark for Scalable Semantic Workloads}
\label{sec:shelob}

\noindent\textbf{Motivation.}
Few benchmarks exist for semantic database systems, and existing ones such as SemBench~\cite{lao2025sembench} target current engines' limits, evaluating join-intensive scenarios at small base scales (e.g., 200--500 rows in primary entity tables). Moreover, their semantic joins often mirror standard NLP tasks---such as checking whether two reviews share the same sentiment---which reduce to independent classification followed by an equijoin rather than exercising foundation-model reasoning. In contrast, real-world analytics require contextual reasoning across records (e.g., whether a corrective action addresses a reported failure under stated applicability conditions) and frequently interleave multiple coupled semantic operators with relational joins, creating optimization opportunities across both semantic operators and relational-semantic boundaries.

\input{tables/sembench}

\noindent\textbf{Benchmark Construction.}
Shelob comprises two scenarios grounded in public real-world records: \textit{Maintenance} and \textit{Ops}. Maintenance models retail product defects and resolution atop TPC-DS~\cite{tpcds}, inspired by NHTSA consumer complaints, recall notices, and manufacturer technical service bulletins~\cite{nhtsa}.
In our running example, Maintenance Q5 matches reports for returns awaiting rework in a given region and month to applicable plans that an eligible site in that region can execute.
Ops models operational incidents, remediation, and service agreements, also atop TPC-DS, drawing on Wikimedia incident reports, server administration logs, and Phabricator tasks~\cite{wikimediaops}, plus public incident management documentation~\cite{gitlabincident}. Rather than generating data independently per query, Shelob simulates underlying business processes to emit structured records and textual documents as complementary evidence, deriving queries from analytical needs with ground truth determined by the generated evidence. Its join queries span three classes---standalone semantic joins, relationally constrained semantic joins, and multi-way joins with interconnected semantic predicates---with both join sides generated from these processes so candidate spaces scale with data size.

\noindent\textbf{Benchmark Statistics.}
We run the same nine Maintenance queries at two scales, extra-small (XS, 2{,}131 documents) and small (S, 6{,}264 documents).
Table~\ref{tab:shelob-stats} summarizes the datasets, candidate spaces, and query complexity of both scenarios, where \#Tables counts distinct input tables, \#Docs counts each narrative-text record once across queries, Mixed counts queries combining relational and semantic joins, and Multi-SJ counts queries with at least two semantic joins (a query may count in both).
Six of the nine Maintenance queries combine conventional filters with semantic
joins. In Ops, Q6 combines one semantic filter with two semantic joins, and
Q9 applies two semantic filters.

%% file: tables/sembench.tex
\begin{table*}[t]
\centering
\caption{SemBench results for two \system{}-Flash decision models and three baselines.
Arrows give the preferred direction. Bold and underlining mark the best and
second-best distinct values, respectively, including ties at the displayed precision. {Darker shades (\magramp) indicate higher orders of
magnitude for cost (from below \$0.001 to \$1 or more) and latency (from below
1 second to 1,000 seconds or more).} 
The overall row reports mean quality, total cost, and total latency.
Ratios are relative to \system{}-Flash (Jev).
Operators are \opF~filter, \opJ~join, \opC~classification, \opR~ranking, and \opL~limit. }
\label{tab:sembench}

\scriptsize
\setlength{\tabcolsep}{2pt}
\setlength{\aboverulesep}{0pt}
\setlength{\belowrulesep}{0pt}
\renewcommand{\arraystretch}{1.2}
\begin{tabular*}{\textwidth}{@{\extracolsep{\fill}}lcc ccc@{\hspace{7pt}}ccc@{\hspace{7pt}}ccc@{\hspace{7pt}}ccc@{\hspace{7pt}}ccc@{}}
\toprule
\addlinespace[2pt]
 & & & \multicolumn{3}{c@{\hspace{7pt}}}{\textbf{\system{}-Flash}~(Jev)}
 & \multicolumn{3}{c@{\hspace{7pt}}}{\textbf{\system{}-Flash}~(d1.2-ultra)}
 & \multicolumn{3}{c@{\hspace{7pt}}}{\textbf{Palimpzest}}
 & \multicolumn{3}{c@{\hspace{7pt}}}{\textbf{LOTUS}}
 & \multicolumn{3}{c@{}}{\textbf{SEMA}} \\
\cmidrule(lr){4-6} \cmidrule(lr){7-9} \cmidrule(lr){10-12} \cmidrule(lr){13-15} \cmidrule(lr){16-18}
Scenario & Query & OP
 & Qual.$\uparrow$ & Cost$\downarrow$ & Lat.$\downarrow$
 & Qual.$\uparrow$ & Cost$\downarrow$ & Lat.$\downarrow$
 & Qual.$\uparrow$ & Cost$\downarrow$ & Lat.$\downarrow$
 & Qual.$\uparrow$ & Cost$\downarrow$ & Lat.$\downarrow$
 & Qual.$\uparrow$ & Cost$\downarrow$ & Lat.$\downarrow$ \\
\midrule
\multirow[t]{10}{*}{\scenlabel{Movie}} & Q1 & \opF\,\opL & \best{1.0000} & \underline{\cst{0.0053}} & \tblatency*{0.56} & \best{1.0000} & \cst{0.0057} & \underline{\tblatency{0.85}} & \best{1.0000} & \cst*{0.0011} & \tblatency{3.72} & \best{1.0000} & \cst{0.0307} & \tblatency{35.69} & \best{1.0000} & \cst{0.0265} & \tblatency{24.29} \\
 & Q2 & \opF\,\opL & \best{1.0000} & \cst*{0.0003} & \tblatency*{0.49} & \best{1.0000} & \cst*{0.0003} & \underline{\tblatency{0.55}} & \underline{0.4000} & \cst{0.0021} & \tblatency{35.43} & \best{1.0000} & \cst{0.0018} & \tblatency{3.88} & \best{1.0000} & \underline{\cst{0.0015}} & \tblatency{2.82} \\
 & Q3 & \opF & \best{0.8235} & \cst*{0.0003} & \tblatency*{0.49} & \underline{0.7778} & \cst*{0.0003} & \underline{\tblatency{0.56}} & \underline{0.7778} & \cst{0.0052} & \tblatency{10.89} & 0.6667 & \cst{0.0018} & \tblatency{4.51} & 0.6667 & \underline{\cst{0.0015}} & \tblatency{2.90} \\
 & Q4 & \opF & \underline{0.9333} & \underline{\cst{0.0005}} & \tblatency*{0.49} & \underline{0.9333} & \cst*{0.0004} & \underline{\tblatency{0.63}} & 0.8677 & \cst{0.0080} & \tblatency{10.27} & \best{1.0000} & \cst{0.0018} & \tblatency{3.65} & \underline{0.9333} & \cst{0.0015} & \tblatency{4.58} \\
 & Q5 & \opJ\,\opL & 0.7000 & \underline{\cst{0.0108}} & \tblatency*{0.71} & 0.4000 & \cst{0.0110} & \underline{\tblatency{1.32}} & \best{0.8421} & \cst{0.0257} & \tblatency{13.25} & 0.6250 & \cst{0.7729} & \tblatency{606.76} & \underline{0.8000} & \cst*{0.0059} & \tblatency{4.07} \\
 & Q6 & \opJ\,\opL & \best{0.9474} & \cst{0.0107} & \tblatency*{0.84} & \best{0.9474} & \cst{0.0109} & \underline{\tblatency{1.42}} & \underline{0.7778} & \underline{\cst{0.0064}} & \tblatency{4.94} & 0.7500 & \cst{0.8066} & \tblatency{609.21} & 0.3158 & \cst*{0.0059} & \tblatency{4.04} \\
 & Q7 & \opJ & \underline{0.7710} & \cst*{0.0896} & \tblatency*{6.72} & \best{0.7767} & \underline{\cst{0.0915}} & \underline{\tblatency{14.27}} & 0.7071 & \cst{4.1656} & \tblatency{1502.31} & 0.3291 & \cst{0.8523} & \tblatency{637.16} & 0.7503 & \cst{1.3899} & \tblatency{1150.92} \\
 & Q8 & \opC & \best{1.0000} & \underline{\cst{0.0006}} & \tblatency*{0.51} & \underline{0.9611} & \cst*{0.0004} & \underline{\tblatency{0.71}} & 0.8608 & \cst{0.0080} & \tblatency{12.75} & \best{1.0000} & \cst{0.0019} & \tblatency{5.79} & \underline{0.9611} & \cst{0.0019} & \tblatency{2.85} \\
 & Q9 & \opR & 0.7653 & \underline{\cst{0.0011}} & \tblatency*{0.53} & \best{0.7660} & \cst*{0.0010} & \underline{\tblatency{0.87}} & \underline{0.7654} & \cst{0.0198} & \tblatency{7.37} & 0.7266 & \cst{0.0061} & \tblatency{8.73} & 0.7155 & \cst{0.0061} & \tblatency{4.35} \\
 & Q10 & \opR & 0.4157 & \underline{\cst{0.0145}} & \tblatency*{0.91} & \underline{0.4340} & \cst*{0.0132} & \underline{\tblatency{1.23}} & \best{0.4464} & \cst{0.1524} & \tblatency{47.43} & 0.4116 & \cst{0.0453} & \tblatency{36.26} & 0.3943 & \cst{0.0453} & \tblatency{23.81} \\
\midrule
\multirow[t]{3}{*}{\scenlabel{E-Commerce}} & Q1 & \opF & \best{1.0000} & \cst*{0.0068} & \tblatency*{0.61} & \best{1.0000} & \underline{\cst{0.0070}} & \underline{\tblatency{1.17}} & \best{1.0000} & \cst{0.0352} & \tblatency{17.06} & \best{1.0000} & \cst{0.0196} & \tblatency{13.68} & \best{1.0000} & \cst{0.0185} & \tblatency{8.91} \\
 & Q5 & \opC & 0.9553 & \underline{\cst{0.0041}} & \tblatency*{0.61} & \best{0.9834} & \cst*{0.0035} & \underline{\tblatency{1.23}} & \best{0.9834} & \cst{0.0258} & \tblatency{10.70} & \underline{0.9676} & \cst{0.0133} & \tblatency{7.24} & \best{0.9834} & \cst{0.0133} & \tblatency{5.04} \\
 & Q7 & \opJ & \underline{0.9194} & \underline{\cst{0.1175}} & \tblatency*{1.17} & \best{0.9276} & \cst{0.1241} & \underline{\tblatency{3.96}} & 0.8252 & \cst{0.8647} & \tblatency{227.72} & 0.6378 & \cst*{0.0971} & \tblatency{59.79} & 0.9181 & \cst{0.4803} & \tblatency{275.20} \\
\midrule
\multirow[t]{5}{*}{\scenlabel{MMQA}} & Q3a & \opF & \underline{0.7879} & \cst*{0.0013} & \tblatency*{0.46} & \best{0.8276} & \cst*{0.0013} & \underline{\tblatency{0.83}} & 0.7500 & \cst{0.0106} & \tblatency{7.35} & 0.7500 & \cst{0.0046} & \tblatency{6.36} & 0.7742 & \underline{\cst{0.0042}} & \tblatency{3.99} \\
 & Q3f & \opF & 0.7500 & \cst*{0.0013} & \tblatency*{0.46} & \underline{0.8571} & \cst*{0.0013} & \underline{\tblatency{0.74}} & \underline{0.8571} & \cst{0.0106} & \tblatency{6.05} & \best{1.0000} & \cst{0.0046} & \tblatency{6.45} & \underline{0.8571} & \underline{\cst{0.0042}} & \tblatency{4.01} \\
 & Q6a & \opF & \best{1.0000} & \cst*{0.0004} & \tblatency*{0.44} & \best{1.0000} & \underline{\cst{0.0005}} & \underline{\tblatency{0.53}} & \best{1.0000} & \cst{0.0088} & \tblatency{6.97} & 0.1000 & \cst{0.0028} & \tblatency{5.86} & \underline{0.1538} & \cst{0.0024} & \tblatency{4.16} \\
 & Q6b & \opF & \best{1.0000} & \cst*{0.0004} & \tblatency*{0.42} & \best{1.0000} & \underline{\cst{0.0005}} & \underline{\tblatency{0.54}} & \best{1.0000} & \cst{0.0088} & \tblatency{6.74} & 0.0870 & \cst{0.0028} & \tblatency{5.93} & \underline{0.4000} & \cst{0.0024} & \tblatency{4.54} \\
 & Q6c & \opF & 0.8333 & \cst*{0.0004} & \tblatency*{0.43} & \underline{0.9091} & \underline{\cst{0.0005}} & \underline{\tblatency{0.54}} & \best{1.0000} & \cst{0.0088} & \tblatency{12.38} & 0.2222 & \cst{0.0028} & \tblatency{7.09} & 0.4444 & \cst{0.0024} & \tblatency{3.99} \\
\midrule
\multirow[t]{3}{*}{\scenlabel{Cars}} & Q1 & \opF & 0.8617 & \cst*{0.1795} & \tblatency*{3.22} & \best{0.8962} & \underline{\cst{0.1882}} & \underline{\tblatency{12.94}} & 0.8162 & \cst{1.1566} & \tblatency{443.13} & \underline{0.8943} & \cst{0.5974} & \tblatency{349.37} & 0.8544 & \cst{0.5564} & \tblatency{278.89} \\
 & Q4 & \opF & \underline{0.9946} & \cst*{0.1794} & \tblatency*{3.69} & 0.9890 & \underline{\cst{0.1882}} & \underline{\tblatency{12.10}} & 0.9923 & \cst{1.1449} & \tblatency{471.49} & \best{0.9951} & \cst{0.5905} & \tblatency{331.62} & 0.9938 & \cst{0.5446} & \tblatency{252.65} \\
 & Q10 & \opC & \best{0.5590} & \underline{\cst{0.5703}} & \underline{\tblatency{17.23}} & 0.5497 & \cst*{0.3220} & \tblatency*{15.71} & 0.5196 & \cst{1.8208} & \tblatency{521.49} & \underline{0.5504} & \cst{0.9108} & \tblatency{351.54} & 0.4231 & \cst{0.7677} & \tblatency{264.10} \\
\midrule
\multicolumn{3}{@{}l}{\textbf{Overall}}
 & \best{0.8580} & \underline{1.1951} & \best{40.99}
 & \underline{0.8541} & \best{0.9719} & \underline{72.70}
 & 0.8185 & 9.4899 & 3379.44
 & 0.7006 & 4.7675 & 3096.57
 & 0.7304 & 3.8824 & 2330.11 \\
\multicolumn{3}{@{}l}{\textit{vs.\ \system{}-Flash (Jev)}}
 & & &
 & & \gain{0.81} & \gain{1.77}
 & & \gain{7.9} & \gain{82.4}
 & & \gain{4.0} & \gain{75.5}
 & & \gain{3.2} & \gain{56.8} \\
\bottomrule
\end{tabular*}
\end{table*}

%% file: 04evaluation.tex
\section{Evaluation}
\label{sec:eval}

\noindent\textbf{Workloads.}
We evaluate \system{} on SemBench (Table~\ref{tab:sembench}) and the two Shelob
workloads (Table~\ref{tab:shelob}) described in Section~\ref{sec:shelob}. We use the 21 text-and-structured-data queries
listed in SemBench's Table~4~\cite{lao2025sembench}. These comprise 10
Movie, 3 E-Commerce, 5 MMQA, and 3 Cars queries, with respective
scale factors of 2{,}000, 500, 200, and 19{,}672.
We also evaluate two additional queries over SemBench E-Commerce products,
EC3 and EC4, each of which combines three semantic filters
(Table~\ref{tab:shelob}).
For Shelob-Maintenance,
we run the same 9 queries at both XS and S to measure how performance
changes with data size. For Shelob-Ops, we evaluate 9 queries, including
one that combines two semantic filters on each incident (Q9).

\begin{table*}[!t]
\centering
\caption{Results on Shelob-Maintenance (XS and S), Shelob-Ops, and two
additional queries over SemBench E-Commerce products. Each system reports quality (F1), cost (USD), and
latency (s).
Arrows give the preferred direction. Bold and underlining mark the best
and second-best distinct values, respectively, including ties, for each
metric within each row among completed runs. $^T$
marks a timeout at 2{,}000\,s. For timed-out runs, S1, S2, and S3 in the
Qual.\ column denote successive semantic stages. Each stage evaluates one
join or filter predicate. We report the percentage of candidates evaluated
at each stage, or the count if the total is unknown. Timeout costs are lower bounds.
\unsup~marks an unsupported query.
}
\label{tab:shelob}
\scriptsize
\definecolor{tbBand}{HTML}{F7F0E6}
\setlength{\tabcolsep}{3pt}
\setlength{\aboverulesep}{0pt}
\setlength{\belowrulesep}{0pt}
\renewcommand{\arraystretch}{1.2}
\begin{tabular}{lc ccc@{\hspace{12pt}}ccc@{\hspace{12pt}}ccc@{\hspace{12pt}}ccc@{\hspace{12pt}}ccc}
\toprule
 & & \multicolumn{3}{c@{\hspace{12pt}}}{\textbf{\system{}}}
 & \multicolumn{3}{@{}c@{\hspace{12pt}}}{\makebox[0pt]{\textbf{\system{} w/o semantic index}}}
 & \multicolumn{3}{@{}c@{\hspace{12pt}}}{\textbf{Palimpzest}}
 & \multicolumn{3}{@{}c@{\hspace{12pt}}}{\textbf{LOTUS}}
 & \multicolumn{3}{@{}c}{\textbf{SEMA}} \\
\cmidrule(l{3pt}r{12pt}){3-5} \cmidrule(l{-5pt}r{7pt}){6-8} \cmidrule(l{0pt}r{12pt}){9-11} \cmidrule(l{0pt}r{12pt}){12-14} \cmidrule(l{0pt}r{3pt}){15-17}
Tier & Query
 & Qual.$\uparrow$ & Cost$\downarrow$ & Lat.$\downarrow$
 & Qual.$\uparrow$ & Cost$\downarrow$ & Lat.$\downarrow$
 & Qual.$\uparrow$ & Cost$\downarrow$ & Lat.$\downarrow$
 & Qual.$\uparrow$ & Cost$\downarrow$ & Lat.$\downarrow$
 & Qual.$\uparrow$ & Cost$\downarrow$ & Lat.$\downarrow$ \\
\midrule
\rowcolor{tbBand}\multicolumn{17}{c}{\rule[-3.5pt]{0pt}{12pt}\footnotesize\textbf{Shelob-Maintenance}} \\
\multirow[t]{9}{*}{\scenlabel{XS}} & Q1
 & 0.8664 & \best{0.3906} & \best{68.88} & \best{0.8885} & \underline{1.0948} & \underline{126.29} & \underline{0.8676} & 3.9547 & 634.01 & 0.7823 & 3.8851 & 924.44 & 0.8632 & 3.2872 & 801.93 \\
 & Q2
 & 0.9634 & \best{0.1112} & \best{35.74} & 0.9550 & \underline{0.5670} & \underline{59.35} & \underline{0.9677} & 2.9169 & 1296.07 & 0.7587 & 1.7890 & 440.12 & \best{0.9782} & 2.2194 & 743.14 \\
 & Q3
 & \best{0.8423} & \best{0.5618} & \best{69.31} & \underline{0.8396} & \underline{1.6822} & \underline{160.32} & \stages{\stg{1} & 100.00\%\\ \stg{2} & 10.51\%} & \spent{7.6083} & \timedout & \stages{\stg{1} & 100.00\%\\ \stg{2} & 0} & \spent{8.3555} & \timedout & \stages{\stg{1} & 8.33\%\\ \stg{2} & 45{,}568} & \spent{5.5132} & \timedout \\
 & Q4
 & \best{0.9360} & \best{0.3084} & \best{47.96} & \underline{0.9262} & \underline{1.4622} & \underline{145.57} & \stages{\stg{1} & 100.00\%\\ \stg{2} & 26.04\%} & \spent{8.4401} & \timedout & \stages{\stg{1} & 100.00\%\\ \stg{2} & 76.17\%} & \spent{6.0283} & \timedout & \stages{\stg{1} & 58.33\%\\ \stg{2} & 22{,}176} & \spent{4.9073} & \timedout \\
 & Q5
 & \best{0.9463} & \best{0.0502} & \best{21.94} & \underline{0.9429} & \underline{0.2151} & \underline{34.59} & \stages{\stg{1} & 100.00\%\\ \stg{2} & 21.12\%} & \spent{7.7895} & \timedout & \stages{\stg{1} & 100.00\%\\ \stg{2} & 63.53\%} & \spent{5.9240} & \timedout & \stages{\stg{1} & 58.33\%\\ \stg{2} & 21{,}694} & \spent{4.8442} & \timedout \\
 & Q6
 & \best{0.9807} & \best{0.1065} & \best{28.42} & \underline{0.9422} & \underline{0.6361} & \underline{56.48} & \stages{\stg{1} & 100.00\%\\ \stg{2} & 23.80\%} & \spent{8.1160} & \timedout & 0.2417 & 3.8800 & 1341.90 & \stages{\stg{1} & 41.67\%\\ \stg{2} & 19{,}967} & \spent{4.0127} & \timedout \\
 & Q7
 & \best{0.9837} & \best{0.1175} & \best{34.68} & \underline{0.9136} & \underline{0.4341} & \underline{48.65} & \stages{\stg{1} & 100.00\%\\ \stg{2} & 27.45\%\\ \stg{3} & 0} & \spent{8.6135} & \timedout & \stages{\stg{1} & 100.00\%\\ \stg{2} & 100.00\%\\ \stg{3} & 0} & \spent{6.1087} & \timedout & \stages{\stg{1} & 54.16\%\\ \stg{2} & 19{,}008\\ \stg{3} & 0} & \spent{4.3414} & \timedout \\
 & Q8
 & \best{1.0000} & \best{0.1407} & \best{35.52} & \best{1.0000} & \underline{0.5158} & \underline{70.47} & \best{1.0000} & 3.2183 & 1247.56 & \underline{0.7000} & 3.9676 & 1244.57 & \unsup & \unsup & \unsup \\
 & Q9
 & \best{0.8800} & \best{0.0457} & \best{26.94} & 0.8704 & \underline{0.2169} & \underline{42.20} & 0.8629 & 2.6827 & 1498.26 & 0.2911 & 1.1748 & 463.37 & \underline{0.8780} & 2.3518 & 722.83 \\
\midrule
\multirow[t]{9}{*}{\scenlabel{S}} & Q1
 & \underline{0.9211} & \best{1.8246} & \best{209.41}   & \best{0.9295} & \underline{4.8440} & \underline{415.92}   & \stages{\stg{1} & 41.20\%} & \spent{9.7489} & \timedout   & \stages{\stg{1} & 0.00\%} & \spent{5.4698} & \timedout   & \stages{\stg{1} & 44.34\%} & \spent{8.8565} & \timedout \\
 & Q2
 & 0.9314 & \best{0.0720} & \best{40.29}   & \best{0.9862} & \underline{0.4955} & \underline{48.26}   & \stages{\stg{1} & 92.52\%} & \spent{11.0271} & \timedout   & 0.6222 & 3.6511 & 903.68   & \underline{0.9817} & 8.9124 & 1828.09 \\
 & Q3
 & \underline{0.8781} & \best{1.8922} & \best{182.96}   & \best{0.9094} & \underline{5.2389} & \underline{416.43}   & \stages{\stg{1} & 49.64\%\\ \stg{2} & 0} & \spent{11.7640} & \timedout   & \stages{\stg{1} & 25.31\%\\ \stg{2} & 0} & \spent{5.7248} & \timedout   & \stages{\stg{1} & 2.59\%\\ \stg{2} & 39{,}887} & \spent{5.1799} & \timedout \\
 & Q4
 & \best{0.9470} & \best{0.9162} & \best{93.38}   & \underline{0.9238} & \underline{6.7523} & \underline{769.61}   & \stages{\stg{1} & 40.43\%\\ \stg{2} & 0} & \spent{12.0027} & \timedout   & \stages{\stg{1} & 0.00\%\\ \stg{2} & 0} & \spent{5.3235} & \timedout   & \stages{\stg{1} & 14.70\%\\ \stg{2} & 41{,}088} & \spent{6.5949} & \timedout \\
 & Q5
 & \best{0.8710} & \best{0.1382} & \best{40.39}   & \underline{0.8121} & \underline{0.6530} & \underline{58.20}   & \stages{\stg{1} & 40.96\%\\ \stg{2} & 0} & \spent{12.0373} & \timedout   & \stages{\stg{1} & 0.00\%\\ \stg{2} & 0} & \spent{5.5795} & \timedout   & \stages{\stg{1} & 14.55\%\\ \stg{2} & 36{,}096} & \spent{6.1551} & \timedout \\
 & Q6
 & \best{0.9198} & \best{0.3959} & \best{37.93}   & \underline{0.8525} & \underline{2.9939} & \underline{222.11}   & \stages{\stg{1} & 43.76\%\\ \stg{2} & 0} & \spent{12.8663} & \timedout   & \stages{\stg{1} & 0.00\%\\ \stg{2} & 0} & \spent{6.5345} & \timedout   & \stages{\stg{1} & 11.59\%\\ \stg{2} & 41{,}088} & \spent{5.9543} & \timedout \\
 & Q7
 & \best{0.9238} & \best{0.2132} & \best{41.76}   & \underline{0.8988} & \underline{0.8897} & \underline{86.32}   & \stages{\stg{1} & 43.23\%\\ \stg{2} & 0\\ \stg{3} & 0} & \spent{12.5558} & \timedout   & \stages{\stg{1} & 0.00\%\\ \stg{2} & 0\\ \stg{3} & 0} & \spent{6.5556} & \timedout   & \stages{\stg{1} & 14.55\%\\ \stg{2} & 30{,}023\\ \stg{3} & 0} & \spent{5.6636} & \timedout \\
 & Q8
 & \best{0.9423} & \best{0.6153} & \best{86.37}   & \underline{0.9216} & \underline{2.3507} & \underline{405.77}   & \stages{\stg{1} & 100.00\%\\ \stg{2} & 1.58\%\\ \stg{3} & 0} & \spent{7.7685} & \timedout   & \stages{\stg{1} & 100.00\%\\ \stg{2} & 0.00\%\\ \stg{3} & 0} & \spent{8.0940} & \timedout   & \unsup & \unsup & \unsup \\
 & Q9
 & \best{0.9486} & \best{0.1029} & \best{33.90}   & \underline{0.9347} & \underline{0.5645} & \underline{156.27}   & \stages{\stg{1} & 100.00\%\\ \stg{2} & 47.75\%} & \spent{10.1178} & \timedout   & 0.1333 & 1.7082 & 544.54   & \stages{\stg{1} & 100.00\%\\ \stg{2} & 43.81\%} & \spent{6.6100} & \timedout \\
\midrule
\rowcolor{tbBand}\multicolumn{17}{c}{\rule[-3.5pt]{0pt}{12pt}\footnotesize\textbf{Shelob-Ops}} \\
 & Q1
 & \best{0.9780} & \best{0.4307} & \best{37.66}   & \underline{0.9768} & \underline{0.5889} & \underline{40.54}   & \stages{\stg{1} & 0.00\%} & \spent{0.0000} & \timedout   & 0.8751 & 1.4327 & 1963.05   & 0.9657 & 1.5100 & 313.92 \\
 & Q2
 & \best{0.9645} & \best{0.0953} & \best{26.74}   & \underline{0.9578} & \underline{0.1488} & \underline{28.65}   & \stages{\stg{1} & 0.00\%\\ \stg{2} & 0} & \spent{0.0000} & \timedout   & 0.7816 & 0.7161 & 892.70   & 0.8960 & 0.7337 & 187.86 \\
 & Q3
 & \best{0.7729} & \best{0.4902} & \best{55.56}   & \underline{0.7590} & \underline{4.9831} & \underline{343.11}   & \stages{\stg{1} & 0.00\%} & \spent{0.0000} & \timedout   & \stages{\stg{1} & 0.00\%} & \spent{0.0000} & \timedout   & \stages{\stg{1} & 66.41\%} & \spent{10.6195} & \timedout \\
 & Q4
 & \best{0.9260} & \best{0.0943} & \best{23.88}   & 0.8925 & \underline{0.4380} & \underline{31.16}   & \underline{0.9059} & 0.7712 & 642.51   & 0.7828 & 0.7861 & 614.15   & 0.8725 & 0.6598 & 122.87 \\
 & Q5
 & \best{0.8450} & \best{0.2254} & \best{46.75}   & \underline{0.7796} & \underline{0.4477} & \underline{52.84}   & \stages{\stg{1} & 0.00\%\\ \stg{2} & 0} & \spent{0.0000} & \timedout   & 0.4891 & 0.9867 & 1349.71   & \unsup & \unsup & \unsup \\
 & Q6
 & \best{0.9340} & \best{0.1537} & \best{26.32}   & \underline{0.9165} & \underline{0.2544} & \underline{33.47}   & \stages{\stg{1} & 100.00\%\\ \stg{2} & 0\\ \stg{3} & 0} & \spent{0.2328} & \timedout   & 0.7383 & 0.5783 & 670.01   & 0.8675 & 0.5820 & 151.03 \\
 & Q7
 & \underline{0.8023} & \best{0.4294} & \best{37.03}   & \best{0.8861} & \underline{0.5888} & \underline{44.91}   & \stages{\stg{1} & 0.00\%} & \spent{0.0000} & \timedout   & 0.4830 & 1.3913 & 1964.58   & 0.7219 & 1.5173 & 329.21 \\
 & Q8
 & 0.9524 & \best{0.1203} & \best{21.36}   & 0.9468 & \underline{0.1294} & \underline{21.55}   & \underline{0.9572} & 0.1854 & 499.26   & 0.9402 & 0.1733 & 124.60   & \best{0.9657} & 0.1637 & 34.32 \\
 & Q9
 & 0.9867 & \best{0.0496} & \best{5.84}   & 0.9853 & \underline{0.0999} & \underline{8.16}   & \underline{0.9926} & 0.3120 & 941.57   & 0.6990 & 0.1433 & 289.60   & \best{0.9985} & 0.2278 & 54.56 \\
\midrule
\rowcolor{tbBand}\multicolumn{17}{c}{\rule[-3.5pt]{0pt}{12pt}\footnotesize\textbf{SemBench Extensions}} \\
 & EC3
 & \underline{0.8877} & \best{0.0132} & \best{8.53}   & \best{0.9140} & \underline{0.0776} & \underline{12.48}   & 0.8696 & 0.4722 & 123.09   & 0.6699 & 0.1373 & 290.69   & 0.8788 & 0.2363 & 96.44 \\
 & EC4
 & \underline{0.9172} & \best{0.0055} & \best{3.43}   & 0.9114 & \underline{0.0549} & \underline{9.47}    & 0.9114 & 0.3857 & 108.18   & 0.6587 & 0.0900 & 261.03   & \best{0.9241} & 0.1942 & 96.77 \\
\bottomrule
\end{tabular}
\end{table*}

\noindent\textbf{Systems and Configurations.}
We compare \system{} with LOTUS~1.2.4~\cite{lotus_2024},
Palimpzest~1.5.3~\cite{palimpzestCIDR}, and SEMA~\cite{qi2026sema}.
All three baselines use \texttt{gpt-6-luna} through the OpenAI API, with
reasoning effort set to \texttt{none} on SemBench and \texttt{medium}
on both Shelob workloads.
Following the SemBench configuration~\cite{lao2025sembench}, we enable
LOTUS's semantic join cascade with \texttt{e5-base-v2} embeddings.
We retain the cascade's default join-level targets for both
precision and recall. Palimpzest selects
operator implementations using its default \texttt{MaxQuality} policy,
with model selection disabled. We use SEMA's default prompt batch size of one
and one voting round.

On SemBench, we run \system{}-Flash in decision-only mode with Jev and
Liquid AI's \texttt{d1.2-ultra}. Both configurations use the same SQL queries
and batched decision inputs, with LLM escalation disabled. On Shelob, we
run \system{} with Jev as the decision model and \texttt{gpt-6-luna}
with \texttt{medium} reasoning effort (same as baselines) for selective escalation.
In the main comparison, the global optimizer targets precision and recall
of 0.90 relative to the all-LLM result on the
reduced query lineage. For calibration (\S\ref{sec:calibration}), each predicate starts with 10 equal-width score bins, and the controller samples 15\% of each predicate's decisions, at least 200 and at most 2{,}000. It schedules the next round once 80\% of the current round's requests have completed. It stops at confidence $1-\delta=0.90$ (Eq.~\ref{eq:joint-quality}) and prices the time of a round that fills all 64 request slots like 2{,}300 judgments ($\lambda$ in Eq.~\ref{eq:global-opt-objective}).
We report this
configuration both with and without semantic indexes.

\noindent\textbf{Execution Protocol and Quality Metrics.}
Each query has a wall-clock limit of 2{,}000\,s and allows up to 64
concurrent requests per model {across all systems}. We report model cost in USD
and elapsed time in seconds. Query latency includes input reads, relational
processing, and model requests.

We score completed queries against each workload's ground-truth answers.
On SemBench, we use the benchmark's per-query metrics~\cite{lao2025sembench}.
On Shelob, we compute F1 by matching rows in the final query output to ground-truth rows.

\noindent\textbf{Environment and Cost Model.}
We run the experiments on a Linux host with two 12-core Intel Xeon Gold
6126 processors at 2.60\,GHz (48 hardware threads in total) and approximately
187\,GiB of RAM. LOTUS computes embeddings on the CPU, and its reported
latency includes this work.
We compute model cost from the token counts reported by the APIs.
For Jev and \texttt{d1.2-ultra}, we use \$0.042 per million input tokens
and \$0 for output. For \texttt{gpt-6-luna}, the rates per million tokens
are \$0.10 for uncached input, \$0.01 for cached input, and \$0.50 for
output, including reasoning tokens.

\subsection{Performance on General Semantic Queries}
\label{sec:eval-sembench}

\noindent\textbf{End-to-End Performance.}
Table~\ref{tab:sembench} shows that \system{}-Flash with Jev completes
all 21 SemBench queries in 40.99\,s at a total model cost of \$1.1951. This gives a
$56.8\times$--$82.4\times$ speedup over the three baselines at 13--31\% of
their model cost. Mean quality is 0.8580, compared with 0.8185 for
Palimpzest, the highest-scoring baseline. \system{}-Flash is faster than all
three baselines on every query, with a mean per-query speedup of $22.0\times$
over the fastest baseline for each query.

\noindent\textbf{Effect of the Decision Model.}
Switching the decision model in \system{}-Flash from Jev to
\texttt{d1.2-ultra} increases total latency from 40.99\,s to 72.70\,s
and reduces total model cost by 18.7\%, from \$1.1951 to \$0.9719.
Mean quality changes from 0.8580 to 0.8541. At the precision shown in
Table~\ref{tab:sembench}, \texttt{d1.2-ultra} scores higher on 9
queries, ties Jev on seven, and scores lower on five.
With \texttt{d1.2-ultra}, \system{}-Flash still completes the 21-query
workload $32.1\times$ faster than SEMA, $42.6\times$ faster than LOTUS,
and $46.5\times$ faster than Palimpzest. On E-Commerce Q7, for example,
it achieves an F1 of 0.9276 in 3.96\,s, a $15.1\times$ speedup over
LOTUS, the fastest baseline on this query (59.79\,s, F1 of 0.6378).
{Because SemBench primarily exercises modest-scale, single-predicate semantic tasks,
\system{}-Flash alone already matches or surpasses LLM-based baselines without indexing or escalation. 
Next, we evaluate full \system{} on Shelob, where
more complex candidate spaces and contextual reasoning predicates (\S\ref{sec:shelob})
require relational reduction, reusable semantic indexing, and global quality control.}

\subsection{Scaling Mixed Relational--Semantic Queries}
\label{sec:eval-maintenance}

\noindent\textbf{End-to-End Performance on Shelob.}
As shown in Table~\ref{tab:shelob}, \system{} with semantic indexes completes
all 9 Maintenance queries at both XS and S and all 9 Ops queries.
Its mean F1 across these 27 queries is 0.9201. Within the same
2{,}000\,s limit, LOTUS completes 15/27, SEMA 11/27, and Palimpzest 7/27.
For the 15 with a baseline result, we identify the fastest and cheapest
completed baseline runs for each query at the same data size.
\system{} achieves a mean speedup of $15.6\times$ over the fastest runs.
Its total model cost is \$2.57, 89.6\% below the \$24.78 total for the
cheapest runs. Even without indexes, \system{} still outperforms all baselines, completing all 27 queries at a $10.1\times$ mean speedup and 72.6\% lower cost (\$6.79). For Maintenance S Q2 and Ops Q7, where indexing
yields lower F1, screening is not the only source
of error: 20 of the 26 missed ground-truth matches
in the former survive index screening, and all
ground-truth answers in the latter remain attainable
after screening.

{On five Maintenance S queries, LOTUS spends \$5.32--\$6.56 per query on
LLM calls to calibrate its join cascade. First-stage progress remains at
0.00\% because it counts only candidate pairs with a final join decision.
On Ops Q3, LOTUS times out while computing embeddings, before
its first LLM call. On five Ops queries, Palimpzest's plans use relational
joins to form candidate pairs before semantic evaluation, and all five runs
time out before the first LLM call.}

\noindent\textbf{Scaling from XS to S.}
For the same 9 Maintenance queries, moving from XS to S increases
\system{}'s total query time from 369.39\,s to 766.39\,s ($2.1\times$)
and total model cost from \$1.83 to \$6.17. Mean F1 decreases from 0.9332
to 0.9203. At least one baseline completes five of the 9 queries on XS
and only two on S (Q2 and Q9).
For example, Q1 joins 609 return reports with 36 known-issue bulletins on XS
and 2{,}200 reports with 72 bulletins on S. This increases the number of
possible pairs before pruning from 21{,}924 to 158{,}400 ($7.2\times$),
while query time rises from 68.88\,s to 209.41\,s ($3.0\times$).
All three baselines complete Q1 on XS and time out on S. 

\subsection{Effectiveness of Relational Reduction}
\label{sec:eval-relational-reduction}

\begin{table}[htbp]
\centering
\caption{Percentage of input rows pruned by relational reduction.
We report Shelob queries whose plans contain ordinary joins and invoke the reducer.
For Ops Q8 and Q9, \unsup~means the reducer did not run.}
\label{tab:relational-pruning}
\small
\setlength{\tabcolsep}{4pt}
\begin{tabular*}{\columnwidth}{@{\extracolsep{\fill}}cccc@{}}
\toprule
Query & Maintenance XS & Maintenance S & Ops \\
\midrule
Q2 & 24.69\% & 69.86\% & 23.37\% \\
Q5 & 77.74\% & 79.54\% &  0.19\% \\
Q6 &  8.61\% &  8.34\% & 24.13\% \\
Q7 & 19.16\% & 34.82\% &  0.00\% \\
Q8 &  0.00\% &  0.00\% & \unsup \\
Q9 & 71.19\% & 74.70\% & \unsup \\
\bottomrule
\end{tabular*}
\end{table}

\noindent\textbf{Relational Pruning.}
Table~\ref{tab:relational-pruning} reports the fraction of input rows
removed by relational reduction in \system{}. We count rows entering the
reduction operators after scan filters have been applied. Across queries,
relational reduction removes 23.85\% of these rows on Maintenance XS,
30.01\% on Maintenance S, and 10.48\% on Ops.
For example, Maintenance Q5 matches return reports to rework plans.
If a report has no matching return record for the requested region, month,
and status, \system{} can discard it before comparing its text with any
plan. On Maintenance S, relational reduction removes 2{,}177 of Q5's
2{,}737 input rows (79.54\%).
Relational reduction also cuts the number of candidate pairs enumerated
in 4 of the 16 queries that use it.
Maintenance S Q9 shows the largest relative decrease, from 62{,}045 pairs
to 4{,}617 (92.6\%). 
Notably, none of the evaluated baselines exploit even this exact relational pruning. Yet relational reduction is only the first stage; when relational selectivity is weak (e.g., Ops Q5 and Q7), \system{} relies on the semantic indexing evaluated in the next section to prune the remaining candidates.

\subsection{Effectiveness and Reusability of Semantic Indexes}
\label{sec:eval-semantic-index}

\begin{table}[htbp]
\centering
\caption{Semantic indexing on Shelob-Maintenance XS. Match loss is the share of
ground-truth matches pruned. F1 loss is the drop in query F1 from 1.0,
assuming perfect judgments on surviving pairs. Q4--Q7 require the same two
indexes, so one cold build serves all four.}
\label{tab:maintenance-xs-index-evaluation}
\scriptsize
\setlength{\tabcolsep}{1pt}
\begin{tabular*}{\columnwidth}{@{\extracolsep{\fill}}l*{9}{c}@{}}
\toprule
 & Q1 & Q2 & Q3 & Q4 & Q5 & Q6 & Q7 & Q8 & Q9 \\
\midrule
\multicolumn{10}{@{}l}{\textit{Pruning effectiveness}} \\
Pruned (\%)$\uparrow$       & 68.92 & 79.50 & 72.06 & 82.83 & 74.60 & 86.35 & 68.83 & 76.91 & 70.39 \\
Match loss (\%)$\downarrow$ & 1.00 & 0.72 & 1.02 & 0.71 & 2.88 & 0.42 & 0.40 & 0.25 & 2.83 \\
F1 loss (\%)$\downarrow$    & 0.50 & 0.36 & 1.45 & 0.40 & 1.02 & 0.00 & 0.00 & 0.00 & 0.90 \\
\addlinespace[3pt]
\multicolumn{10}{@{}l}{\textit{Cold build}} \\
Cost (\$)$\downarrow$       & 0.5610 & 0.1586 & 0.6458 & \multicolumn{4}{c}{\shared{0.4550}} & 0.5550 & 0.3059 \\
Latency (s)$\downarrow$     & 566.01 & 256.28 & 510.96 & \multicolumn{4}{c}{\shared{368.08}} & 349.03 & 298.70 \\
\bottomrule
\end{tabular*}
\end{table}

\noindent\textbf{Pruning and Query Performance.}
Across the 9 Maintenance XS queries in Table~\ref{tab:maintenance-xs-index-evaluation},
the semantic indexes prune 76.51\% of all candidate pairs and retain
99.16\% of all ground-truth predicate matches.
Table~\ref{tab:shelob} shows that using prebuilt indexes lowers both query
latency and model cost on all 27 Shelob queries. Together, the
queries run $2.77\times$ faster and cost 74.3\% less to execute than
with indexes disabled. Mean output F1 is 0.9201 with indexes and 0.9092
without them.

\noindent\textbf{Construction Cost and Amortization.}
For each Maintenance XS query, we build its required indexes together from
a cold start, with up to 64 concurrent model requests.
Using the build costs in Table~\ref{tab:maintenance-xs-index-evaluation} and the per-query
savings in Table~\ref{tab:shelob}, we estimate that a query run on its
own recovers the model cost of its indexes in 1--3 executions
and the build time in 4--30 executions.
For example, Q4--Q7 share two indexes that together cost \$0.4550 and take
368.08\,s to build. Once built, they save \$2.16 in model cost and
152.29\,s in query time across one execution of each query. At these
rates, one pass through Q4--Q7 recovers the build cost and three passes
recover the build time.
{Given this modest construction overhead, it is also
feasible to build semantic indexes on demand{, or asynchronously in the background,} for incoming queries when the
workload is unknown in advance.} 

\begin{table}[htbp]
\centering
\caption{Incremental index reuse on Shelob-Maintenance.
We compare updating each XS index to S with rebuilding it from scratch on S.
Both methods use the same S candidate pairs for each index.
}
\label{tab:maintenance-index-reuse}
\scriptsize
\setlength{\tabcolsep}{1pt}
\begin{tabular*}{\columnwidth}{@{\extracolsep{\fill}}l*{6}{r}@{}}
\toprule
 & \multicolumn{2}{c}{Cost (\$)$\downarrow$}
 & \multicolumn{2}{c}{Pruned (\%)$\uparrow$}
 & \multicolumn{2}{c}{Match loss (\%)$\downarrow$} \\
\cmidrule(lr){2-3}\cmidrule(lr){4-5}\cmidrule(l){6-7}
Index (queries) & Update & Rebuild & Update & Rebuild & Update & Rebuild \\
\midrule
$I_1$ (Q1, Q3)     & 0.2501 & 0.6937 & 58.00 & 78.54 & 0.92 & 0.31 \\
$I_2$ (Q2, Q3)     & 0.0703 & 0.1812 & 85.72 & 82.87 & 0.00 & 2.78 \\
$I_3$ (Q4--Q7, Q9) & 0.1879 & 0.5670 & 82.44 & 92.79 & 0.32 & 0.56 \\
$I_4$ (Q4--Q7)     & 0.0924 & 0.2815 & 51.74 & 54.51 & 0.00 & 0.00 \\
$I_5$ (Q8)         & 0.1197 & 0.3233 & 71.10 & 72.43 & 0.35 & 0.21 \\
$I_6$ (Q8)         & 0.1148 & 0.3476 & 84.47 & 85.73 & 0.49 & 0.00 \\
$I_7$ (Q8)         & 0.0893 & 0.2392 & 85.51 & 85.59 & 2.35 & 0.59 \\
$I_8$ (Q9)         & 0.0403 & 0.1410 & 67.36 & 81.39 & 0.00 & 0.00 \\
\bottomrule
\end{tabular*}
\end{table}

\noindent\textbf{Incremental Index Reuse.}
When updating an index from Maintenance XS to S, \system{} reuses extracted
requirements and cached scores for unchanged records and recalibrates its
pruning thresholds on S. As shown in Table~\ref{tab:maintenance-index-reuse},
updating costs less than rebuilding for all eight indexes, reducing total
model cost by 65.2\%. Across the same 479{,}160 candidate pairs on S, the
updated indexes prune 72.24\% and the rebuilt indexes prune 83.89\%.
Match loss is below 1\% for seven of the eight updated indexes and
reaches 2.35\% for Q8's full repair coverage predicate ($I_7$).

\subsection{Quality-Aware Global Optimization}
\label{sec:eval-global-optimizer}

\begin{figure}[htbp]
\centering
\includegraphics[width=\columnwidth]{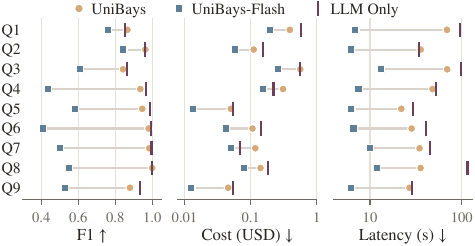}
\caption{Execution modes on Shelob-Maintenance XS with semantic indexing enabled.
LLM Only uses \texttt{gpt-6-luna} for every semantic decision.
Cost and latency use log scales.}
\label{fig:maintenance-xs-flash}
\end{figure}

\noindent\textbf{Execution Modes and Optimizer Ablation.}
Figure~\ref{fig:maintenance-xs-flash} compares \system{}-Flash, \system{},
and LLM Only on the 9 Maintenance XS queries with semantic indexes enabled. 
At query-level precision and recall targets of 0.90, selective LLM escalation
improves output F1 over \system{}-Flash on every query. Mean F1 rises from 0.5806 to
0.9332, while total query time increases from 74.93\,s to 369.39\,s and
total model cost rises from \$0.86 to \$1.83. LLM Only achieves a mean F1
of 0.9511. Relative to LLM Only, \system{} reduces total query time by
31.4\% and total model cost by 8.8\%. 

{On Q4 and Q7, the LLM still evaluates 60\% and 56\% of Jev-scored
pairs for calibration and escalation, so Jev's overhead slightly exceeds the
saved LLM cost---though \system{} spends only \$0.31 and \$0.12 versus
\$4.34--\$8.61 before timeout for all baselines (Table~\ref{tab:shelob}).
In future work, we plan to use cost estimates to bypass the decision model on
such high-escalation predicates.}

\begin{figure}[htbp]
\centering
\includegraphics[width=\columnwidth]{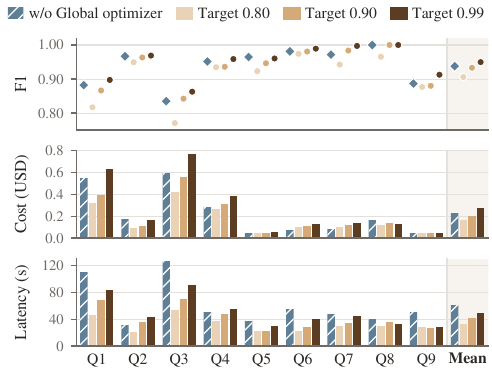}
\caption{Global optimizer ablation and target sensitivity on
Shelob-Maintenance XS. For the global optimizer, the precision and recall
targets both take the value in the legend. All runs enable the semantic index.}
\label{fig:maintenance-xs-global}
\end{figure}

Figure~\ref{fig:maintenance-xs-global} compares the global optimizer at
the same 0.90 target with the operator-level cascades used when global
optimization is disabled. Each cascade uses two score thresholds calibrated
on an LLM-labeled sample for its predicate to accept high-scoring candidates,
reject low-scoring ones, and send those in between to the LLM.
The global optimizer speeds up eight of the
9 queries, reducing total query time by 31.9\% and total model cost
by 7.6\%. Mean F1 is 0.9378 with operator-level cascades and 0.9332
with global optimization. For example, on Q3's two semantic joins,
global optimization reduces the number of items sent to the LLM from
5{,}584 to 4{,}182 and query time from 125.05\,s to 69.31\,s.

\noindent\textbf{Sensitivity to Precision and Recall Targets.}
Figure~\ref{fig:maintenance-xs-global} varies the precision and recall
targets together on Maintenance XS.
Measured against
the benchmark ground truth, mean F1 rises from 0.9059 at a target of
0.80 to 0.9332 at 0.90 and 0.9497 at 0.99. All 9 queries achieve
higher F1 at 0.99 than at 0.80. Over that range, total model cost rises
by 60.9\% and total query time by 54.2\%.

\noindent\textbf{Multiple Semantic Filters.}
On the two extended SemBench queries with three
semantic filters (EC3 and EC4 in Table~\ref{tab:shelob}),
\system{} achieves F1 scores of 0.8877 and 0.9172,
with 11.3$\times$ and 28.2$\times$ speedups over
the fastest baselines, respectively.
These results demonstrate that our lineage-based
global optimization also applies to queries with
multiple semantic filters.

%% file: 07related.tex
\section{Related Work}
\label{sec:related}

\noindent\textbf{Semantic Database Systems and Optimization.}
Integrating machine learning into databases spans early in-database analytics and tensor runtimes---such as MADlib~\cite{mad_12}, in-database deep learning operators~\cite{konstantinos_2020, rieger_2022, klabe_2023}, and relational matrix encodings~\cite{Schüle2024}---to recent LLM-powered semantic query engines~\cite{ai4db_2021, llm_survey_2025, zhao2025access}. Existing engines address frontier-LLM cost and latency along four lines: (1)~\emph{batching and in-engine execution} in LOTUS~\cite{lotus_2024} (over vLLM~\cite{vllm}), Flock~\cite{flock_2025}, iPDB~\cite{ipdb_2026, kumarasinghe2026ipdb} (inside DuckDB~\cite{duckdb_2019}), EvaDB~\cite{evadb_2023}, and Aero~\cite{aero_2025}; (2)~\emph{model cascades} in Palimpzest~\cite{palimpzestCIDR} and Abacus~\cite{abacus} that escalate uncertain items from smaller to frontier generative models; (3)~\emph{rewriting, fusion, and compilation} in DocETL~\cite{docetl_2025} (agentic pipeline decomposition), SEMA~\cite{qi2026sema} (expression compression, predicate deduction, operator fusion, and prompt batching in DuckDB), and CADENZA~\cite{ha2026cadenza} (Bayesian-tuned per-operator DAGs); and (4)~\emph{approximation and proxy models} in ThalamusDB~\cite{thalamusdb} (selective evaluation with user-guided labeling) and BigQuery/AlloyDB~\cite{bigquery_proxy_2026} (linear proxies over text embeddings for \lstinline{AI.IF} and \lstinline{AI.RANK}). However, these generative engines still incur large-model inference costs and optimize operators individually without global lineage control, while embedding proxies~\cite{bigquery_proxy_2026} require dense vector storage, online per-predicate fitting, and degrade under class imbalance. \system{} instead couples zero-shot decision models with relational pruning, reusable proposition-based indexing, and query-level global optimization.

\noindent\textbf{Semantic Joins and Algorithmic Reductions.}
Semantic joins over large tables face an $O(\vert L\vert \cdot \vert R\vert)$ candidate space. LOTUS~\cite{lotus_2024} uses a \emph{Map-Search-Filter} pattern with approximate nearest neighbor (ANN) vector search before LLM verification, which struggles on logical or compatibility predicates and leaves relational dangling tuples unpruned. FDJ~\cite{decomp_join:2025} instead extracts structured attribute features from unstructured text to prune pairs with accuracy guarantees, but it constructs a separate decomposition for a single join and verifies every surviving pair with an LLM. In contrast, \system{} combines two complementary layers: exact Yannakakis-style semijoin reduction~\cite{yannakakis, rpt, rpt+} over explicit relational components to remove structurally unsupported tuples upfront, and a reusable proposition-based semantic index (\S\ref{sec:semantic-index}) that stores per-record requirements and decision-model scores reusable across queries and data snapshots, handing surviving pairs to the global optimizer (\S\ref{sec:global-optimizer}) rather than verifying all of them with an LLM.

\noindent\textbf{Non-Generative Decision Models.}
Recent work has introduced compact, non-generative ``System One'' decision models---both commercial~\cite{typesafe_jev_2026, liquid_d1_2026, microsoft_decision1_2026, openai_decisions_2026} and open-weight or teacher-distilled~\cite{duan2026general, wu2026decisionrank}---that score inputs against a natural language specification in a single forward pass without per-predicate training. While Ling et al.~\cite{jev_in_the_wild_2026} observed rapid adoption in agentic routing and guardrails, open-ended agent workflows often require free-form generation, whereas relational predicates directly match discrete typed decisions. Because both independent evaluations~\cite{duan2026general} and our measurements show that raw decision scores are uncalibrated relative to reasoning LLMs, \system{} pairs them with online score-bin calibration and selective LLM escalation.

\noindent\textbf{Stochastic Optimization and Adaptive Evaluation.}
In mixed relational-semantic queries, whether each candidate output tuple survives is governed by a Boolean lineage formula over costly, uncertain model judgments---a setting closely connected to sequential testing and expensive-predicate ordering in databases. In theoretical computer science, \emph{Stochastic Boolean Function Evaluation} (SBFE) formalizes determining a Boolean function's value at minimum expected testing cost. Deshpande et al.~\cite{deshpande2016sssc} derive approximation algorithms for structured classes of SBFE by reducing them to \emph{Stochastic Submodular Set Cover} (SSSC) via submodular utility functions. Because sequential one-at-a-time testing sacrifices model-serving parallelism, \emph{limited-adaptivity SSSC}~\cite{agarwal2019limited} further characterizes the trade-off between the number of batched adaptive rounds and expected testing cost, though it counts rounds and tests without modeling variable per-round wall-clock latency under concurrent API calls. Drawing on these foundations, \system{} formulates global semantic execution over shared Boolean query lineage, jointly optimizing monetary cost and parallel waiting latency under explicit query-level precision and recall targets (\S\ref{sec:global-optimizer}).

Finally, \system{} substantially expands our preliminary prototype report~\cite{wang2026jevdb}. {Its global optimizer builds on the query-level quality targets and contribution-weighted decision pricing from our theoretical study~\cite{kim2026plans}, and \system{} complements it} with an end-to-end engine featuring multi-backend decision models, reusable proposition-based indexing, and practical global optimization.

%% file: 08conclusion.tex
\section{Conclusion}
\label{sec:conclusion}

We presented \system{}, a semantic database system that prunes before it infers and optimizes inference for the query as a whole. Exact relational reduction and a reusable proposition-based index shrink the candidates of each semantic predicate. A global optimizer then scores the remaining decisions with a decision model and sends to the LLM only those that matter for query-level precision and recall. Across SemBench and our new Shelob benchmark, \system{} delivers order-of-magnitude reductions in latency and model cost under query-level quality targets, scaling cleanly to billion-scale multi-join candidate spaces where existing generative baselines time out.